%% file: Main.tex
\documentclass[sigconf,10pt,nonacm]{acmart}

\setcopyright{none}
\renewcommand\footnotetextcopyrightpermission[1]{}

\usepackage{multirow}
\usepackage{makecell}
\usepackage{stfloats}
\usepackage{bm}
\usepackage{enumitem}
\usepackage{subcaption}
\usepackage{siunitx}

\newcommand{\systemname}{HubTag}

\newif\ifshownotes \shownotesfalse
\ifshownotes
  \newcommand{\todo}[1]{\textcolor{red}{[TODO: #1]}}
\else
  \newcommand{\todo}[1]{}
\fi

\renewcommand{\refname}{REFERENCES}
\renewcommand{\abstractname}{ABSTRACT}
\begin{document}

\title{{\systemname}: Reading Multiple Off-the-Shelf Sensors from a Single Ultra-Low-Power Backscatter Tag}

\author{Bolin Chu}
\email{bolinchu@sjtu.edu.cn}

\author{Mingqi Xie}
\email{Xiemingqi\_chel@sjtu.edu.cn}

\author{Qinyu Wang}
\email{7Ran@sjtu.edu.cn}

\author{Bin Lu}
\email{robinlu1209@sjtu.edu.cn}

\author{Meng Jin}
\authornote{Corresponding author.}
\email{jinm@sjtu.edu.cn}

\author{Xinbing Wang}
\email{xwang8@sjtu.edu.cn}

\affiliation{%
  \institution{Shanghai Jiao Tong University}
  \city{Shanghai}
  \country{China}
}

\renewcommand{\shortauthors}{Chu et al.}

\makeatletter
\renewcommand{\@mkauthors@iii}{%
  \gdef\@currentauthors{}%
  \def\and{}%
  \def\@author##1{%
    \ifx\@currentauthors\@empty
      \gdef\@currentauthors{##1}%
    \else
      \g@addto@macro\@currentauthors{, ##1}%
    \fi
  }%
  \def\email##1##2{}%
  \def\affiliation##1##2{}%
  \addresses
  \global\setbox\mktitle@bx=\vbox{%
    \unvbox\mktitle@bx
    \par\medskip
    \hsize=\textwidth
    \parindent=0pt
    \centering
    {\normalfont\fontsize{12}{14}\selectfont
      \@currentauthors\par}
    {\normalfont\fontsize{10}{12}\selectfont
      Shanghai Jiao Tong University\par
      \{bolinchu, Xiemingqi\_chel, 7Ran, robinlu1209, jinm, xwang8\}@sjtu.edu.cn\par}
    \bigskip
  }%
}
\makeatother

\begin{abstract}

This paper presents \systemname, an ultra-low-power backscatter tag that connects multiple off-the-shelf sensors and supports concurrent readout of many such tags.
Our key idea is to let each sensor directly set a different property of the same backscatter signal.
This direct encoding substantially reduces tag power consumption by eliminating the need for a separate sampling and multiplexing stage.
The receiver can then recover each sensor reading separately within each tag.
Meanwhile, since each tag's frequency stays fixed as the readings change, it can serve as the tag ID, allowing a single receiver to read many tags concurrently.
Experiments show that \systemname\ recovers the sensor output with a median relative error below 0.6\%, and this accuracy holds as the number of concurrent tags increases from 1 to 12.
During work intervals, our PCB prototype consumes 37.9--94.5\,$\mu$W and ASIC simulations yield 0.50--0.95\,$\mu$W.
We further demonstrate \systemname\ with case studies in potted plant monitoring and gesture recognition.
\end{abstract}

\maketitle

\input{Sec.1-Introduction_v4.tex}

\input{Sec.2-Background.tex}
\input{Sec.3-Overview.tex}
\input{Sec.4-TagDesign}

\input{Sec.5-Decoder.tex}

\input{Evaluation.tex}
\input{RelatedWork.tex}
\input{Conclusion.tex}

\bibliographystyle{abbrv}
\bibliography{Ref}

\appendix
\input{Appendix.tex}

\end{document}

%% file: Sec.1-Introduction_v4.tex
\section{INTRODUCTION}\label{sec:intro}

Backscatter sensing brings battery-free, low-cost, main\-te\-nance-free sensing to everyday objects~\cite{xie2024enabling,zhang2011moo,varshney2017vls}, with a wide range of applications, including health monitoring~\cite{jiao2024zeroecg,ranganathan2018rfbandaid,wang2018rfecg,li2024cyclops,mohammed2025bodyring}, environmental monitoring~\cite{rtsense,sun2024gastag}, and smart agriculture~\cite{wang2020soil,wang2026soilnutri,sun2024rfegg}.
Many of these applications require jointly measuring multiple physical quantities at each of many sensing locations. 
For example, electronic skins integrate bending and pressure sensors on individual fingers to capture hand gestures and grasping forces, while requiring the sensing devices to remain compact and lightweight \cite{wiforce,rftactrix,handysense,murphy2026wire,rohal2024crosstalk,liu2019fabric,liu2021wrhand,park2011egesture,zhang2018findroid}.
The same need for multi-sensor sensing arises at larger spatial scales. 
In a greenhouse, growers monitor leaf temperature, soil moisture, light exposure, and weight across numerous plants to assess their individual health and spatial variations in their responses to irrigation~\cite{cardamis2025leafeon,wang2026isacsoil}. 
In structural health monitoring, sensors distributed across a bridge jointly measure strain, crack width, temperature, and humidity to distinguish structural damage from environmental variations~\cite{ecocapsule}. 
Across these applications, the growing number of sensing locations and modalities calls for a backscatter sensing system that satisfies three requirements simultaneously:

\begin{itemize}[leftmargin=*,nosep]
    \item \textbf{Multi-sensor on one tag.} 
    Each monitoring location requires several sensing modalities. 
    Deploying a separate tag for each sensor increases the installation footprint, introduces coupling between nearby antennas~\cite{li2026matrix,bhat2024zensetag,jin2018rfwear,jin2018wish}, and multiplies the number of wireless devices that the reader must handle.
    \item \textbf{Concurrent readout of multiple tags.} In the above applications, the tags at all locations report their readings continuously.
    When multiple tags operate simultaneously, the reader should be able to separate their superposed signals and recover their sensor readings without sequentially polling individual tags.
    \item \textbf{Ultra-low power.} With many tags deployed over a large area, particularly at locations that are difficult to access, battery replacement becomes a major burden~\cite{kortbeek2020bfree,dsouza2026cheetah,yildiz2026bionic,kim2022pvot,ni2024rehsense,truong2018capband,ma2019solargest}.
    Ideally, each tag should operate within the limited $\mu$W-level budget of RF energy harvesting~\cite{ibrahim2024scaled}.
\end{itemize}

Unfortunately, no existing system meets all three requirements.
Most backscatter sensing tags carry a single reading, which modulates a particular property of the reflected signal, such as its frequency, amplitude, or phase~\cite{rtsense,wang2020soil,sun2024gastag,ranganathan2018rfbandaid,bletsas,fastloc,bhat2024zensetag}.
Recent efforts have explored multiplexing multiple sensors on a single tag. 
For example, the microphone array backscatter sensor~\cite{micarray} polls multiple microphones in turn using an FPGA.
Although these approaches enable multi-sensor sensing, they introduce additional circuitry for acquiring and multiplexing sensor readings.

Matrix~\cite{li2026matrix}, the work closest to ours, takes a more power-efficient approach by multiplexing multiple sensor readings in the analog domain. 
However, its design is still based on encoding multiple sensor readings into a single property of the backscatter signal---its frequency. 
This leads to two limitations. 
First, combining multiple readings into a single signal requires dedicated multiplexing circuitry with a continuously biased amplifier and a comparator per sensor, incurring high power consumption (1.36--2.32~mW on its PCB prototype).
Second, using frequency to distinguish sensor combinations consumes the very spectrum resources that would otherwise be used to distinguish concurrent tags, as in many existing backscatter systems~\cite{xie2024enabling,zhu2025nano,quinid,hawkeye,ranganathan2018rfbandaid}.

\begin{figure}[t]
    \centering
    \includegraphics[width=0.99\linewidth]{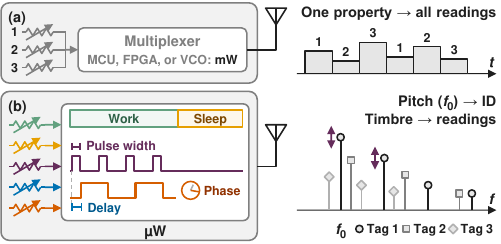}
    \caption{Carrying multiple sensors on one tag. (a) Existing tags multiplex readings into one stream of one signal property. (b) In \systemname, each sensor sets its own property.}
    \label{fig:intro}
\end{figure}

These limitations reveal a fundamental difficulty in extending the sensing capability of backscatter tags: existing sensor multiplexing mechanisms need to synthesize a signal to carry multiple sensor readings, which introduces additional hardware overhead, consumes spectrum resources, or both, as shown in Fig.~\ref{fig:intro}(a).
We address these problems based on two insights:

\noindent{\bf (1) Even a simple periodic square wave inherently provides multiple properties for conveying information.} 
Consider a backscatter tag that periodically toggles an RF switch at a fixed rate. 
Although generating this signal requires only a low-frequency oscillator and an RF switch, the resulting signal exhibits a rich harmonic structure.
The fundamental frequency fixes where the spectral lines sit, while the waveform shape changes their relative heights and phases (Fig.~\ref{fig:intro}(b)).
Music offers an analogy: the pitch of a note is set by its fundamental frequency, yet the same pitch played on different instruments differs in \textbf{timbre}.

\noindent\textbf{(2) Waveform properties can be controlled directly by the resistance or capacitance of individual sensors through ultra-low-power circuits.}
For example, a sensor can control the pulse width of a waveform by varying the charging time of an RC circuit, or alter the reflection phase by tuning the load impedance of an RF switch.
In both cases, the sensor itself becomes part of the modulation circuitry, eliminating the need for a separate signal synthesis stage.

Based on those observations, we present {\systemname}, an ultra-low-power backscatter sensing system that supports concurrent readout of multiple tags, each interfacing with multiple off-the-shelf sensors.
Rather than first combining multiple sensor readings and then modulating the resulting signal, {\systemname} generates a simple periodic square wave and lets individual sensors directly shape different properties of the waveform to convey sensing information.
We call this design \emph{timbre encoding}.
The tag ID is encoded in the fundamental frequency of the signal.

Realizing this idea, however, is non-trivial.
A signal property is useful for our purpose only if it satisfies three conditions: (i) it can be directly controlled by a sensor using ultra-low-power circuitry; (ii) it can vary without moving the tag's nominal spectral lines; and (iii) it can be recovered separately from other sensor readings and unknown wireless channel effects.

We identify five such properties (Fig.~\ref{fig:intro}(b)). 
The first three are {\bf pulse width}, {\bf work duration}, and {\bf sleep duration}, all of which can be directly controlled through simple RC circuits.
They can be recovered from relative harmonic amplitudes and the temporal presence of spectral lines, making them separately recoverable under common channel effects. 
Two further possibilities are to shift the waveform in time and to change its reflection phase, both achievable through simple timing and load-control circuits without shifting spectral lines.
However, without synchronization to the tag's clock, the receiver has no timing reference for measuring the time shift, and the observed reflection phase also includes the unknown channel phase.
We therefore introduce a second reflection branch that shares the clock and antenna with the first.
Two sensors then set the {\bf relative delay} between the switching edges of the two branches and the {\bf relative phase} between their reflections.
Using one branch as the reference for the other removes both unknowns, and these relative quantities can be recovered from the phase slope across the spectral lines and their common phase shift, respectively.
Because the receiver uses each tag's own signal as the reference, we call this method \emph{self-referenced demodulation}.

Compared with the existing sensor multiplexing mechanisms, {\systemname} yields two benefits:

\noindent\textbf{(1) Concurrent readout without coordination.}
Each sensor sets its own property of the reflected signal without moving the tag's spectral lines, so the spectral lines of different tags stay clear of one another as the sensor readings vary.
Multiple tags can therefore operate independently and be read concurrently without protocol coordination.

\noindent\textbf{(2) Ultra-low power.}
\systemname\ achieves ultra-low power consumption through its simple tag-side operation.
The tag only needs to toggle its RF switches at a fixed low rate, and each sensor adds only a few analog components and logic gates.
Since each sensor sets a timing or a reflection load directly by its resistance or capacitance, the tag needs no MCU, ADC, or op-amp to sample, poll, or combine the readings.

We implement \systemname\ tags on PCBs and build the receiver on a USRP N210 software-defined radio at 915~MHz.
Our experiments demonstrate readout of five different physical quantities using off-the-shelf sensors on a single tag.
The receiver recovers the resistance at each of the tag's five inputs with a median relative error below 0.6\%, and this accuracy is maintained with 12 tags operating concurrently.
During work intervals, the tag consumes 37.9--94.5\,$\mu$W on the PCB prototype and 0.50--0.95\,$\mu$W in ASIC simulation, including the power drawn by its sensors.
This is more than an order of magnitude lower than that of existing multi-sensor backscatter tags~\cite{yeager2008wisp,li2026matrix}.
We also demonstrate \systemname\ by monitoring potted plants with five tags for 18 hours, each reporting five different physical quantities, and by recognizing hand gestures with one wrist-worn tag that tracks the bending of all five fingers.

\noindent\textbf{Contributions.} We make the following contributions:
\begin{itemize}[leftmargin=*,nosep]
    \item We present \systemname, the first ultra-low-power backscatter system to read multi-sensor tags concurrently.
    \item We propose timbre encoding to let multiple sensors directly shape one reflected signal without dedicated multiplexing circuitry, and self-referenced demodulation to recover the readings of concurrent tags without protocol coordination.
    \item We implement a prototype of \systemname, demonstrating accurate multi-sensor readout, concurrent readout of multiple tags, and $\mu$W-level power consumption across various scenarios.
\end{itemize}

%% file: Sec.2-Background.tex
\section{BACKGROUND}
\label{sec:background}

This section introduces how backscatter tags encode information in reflected signals and how these signals appear in the frequency domain.

\begin{figure}[t]
    \centering
     \includegraphics[width=\linewidth]{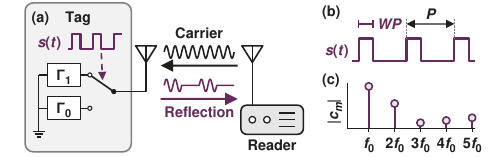}
    \caption{Backscatter modulation and its spectrum. (a) Backscatter model. (b) The square-wave switching waveform. (c) Its harmonic spectrum.}
    \label{fig:background}
\end{figure}

\noindent\textbf{Backscatter Signal Model.}
A backscatter tag conveys information by modulating the carrier signal~\cite{xu2018tutorial,guo2022transformer,varshney2019tunnel,zhu2025nano,du2023tiscatter,chae2024mmcomb}.
As shown in Fig.~\ref{fig:background}(a), an RF switch connects the tag antenna alternately to two loads, switching its reflection coefficient between $\Gamma_0$ and $\Gamma_1$.
The reflection coefficient is a complex quantity whose magnitude and phase depend on the load impedance.
We denote the binary switching waveform by $s(t)$, which equals 0 or 1 when the switch selects $\Gamma_0$ or $\Gamma_1$, respectively.
The down-converted signal received at the reader is represented as:
\begin{equation}
    y(t) = h\Delta\Gamma\,s(t) + n(t),
    \label{eq:background_signal}
\end{equation}
where $\Delta\Gamma = \Gamma_1 - \Gamma_0$ denotes the difference between the two reflection coefficients.
$h = \alpha e^{j\theta}$ represents the wireless channel, where $\alpha$ and $\theta$ denote the amplitude attenuation and phase shift along the propagation path.
$n(t)$ denotes noise. 

Low-power backscatter tags often use a low-frequency oscillator to drive the RF switch directly~\cite{varshney2017lorea,xie2024enabling,ranganathan2018rfbandaid,bletsas}, producing a square-wave switching waveform $s(t)$. 
According to Eq.~\eqref{eq:background_signal}, the tag's modulation spectrum is the spectrum of this square wave scaled by the complex factor $h\Delta\Gamma$. 

\noindent\textbf{Spectrum of a Square Wave.}
As shown in Fig.~\ref{fig:background}(b), a square wave is characterized by its period $P$ and its pulse width $W$, the fraction of each period during which it is high.
In the frequency domain, it produces discrete spectral lines at integer multiples of the fundamental frequency $f_0 = 1/P$, as illustrated in Fig.~\ref{fig:background}(c).
The complex amplitude of its $m$-th harmonic is
\begin{equation}
    {c_m = \frac{\sin(\pi mW)}{\pi m}
    e^{-j2\pi m\left(\frac{t_0}{P}+\frac{W}{2}\right)},
    \qquad m = 1,2,\ldots,}
    \label{eq:background_fourier}
\end{equation}
where $t_0$ is the time of a rising edge. Eq.~\eqref{eq:background_fourier} reveals three features of this spectrum:

\begin{itemize}[leftmargin=*,nosep]
    \item The spectral line locations are determined only by the fundamental frequency.
    \item The relative amplitudes of different spectral lines depend only on the pulse width. 
    In particular, when $W = 0.5$, all even-order harmonics vanish, leaving only odd-order harmonics.
    \item Shifting the waveform in time by $\Delta t$ preserves the spectral amplitudes and introduces a phase shift of $-2\pi m\Delta t/P$ at the $m$-th harmonic. The phase shift varies linearly with the harmonic index, with a slope determined by the normalized shift $\Delta t/P$.
\end{itemize}

In short, the fundamental frequency sets where the spectral lines sit, while the pulse width and a time shift change only their relative amplitudes and phases.

%% file: Sec.3-Overview.tex
\section{OVERVIEW}
\label{sec:overview}

\begin{figure*}[t]
    \centering
    \includegraphics[width=0.992\textwidth]{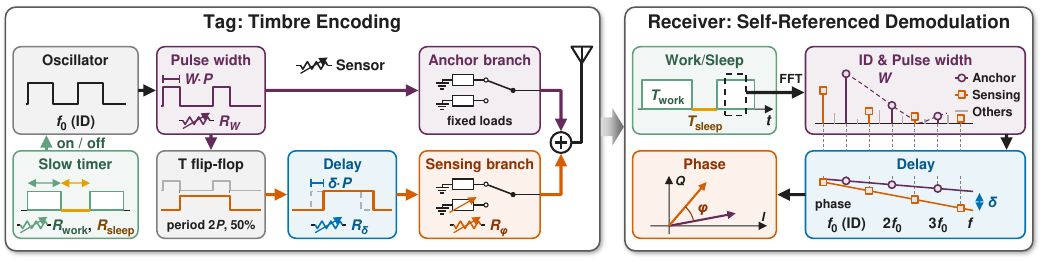}
    \caption{Overview of \systemname: timbre encoding at the tag and self-referenced demodulation at the receiver.}
    \label{fig:overview}
\end{figure*}

Fig.~\ref{fig:overview} shows the two parts of \systemname: timbre encoding at the tag and self-referenced demodulation at the receiver.

\noindent\textbf{Timbre Encoding.}
The tag uses two reflection branches: an anchor branch with fixed loads and a sensing branch.
Each branch consists of an RF switch and its loads.
The two branches share one antenna and a clock at the fundamental frequency $f_0$, which serves as the tag ID.
On the anchor branch, one sensor sets the pulse width $W$ of its switching waveform.
A T flip-flop derives the sensing waveform from the anchor waveform, with twice the anchor period and a fixed pulse width of 50\% of its own period.
Its spectral lines (sensing spectral lines) therefore fall halfway between those of the anchor branch (anchor spectral lines) (Sec.~\ref{sec:branch_separation}).
On the sensing branch, one sensor sets the relative delay $\delta$ of this waveform, and another sets the relative phase $\varphi$, both measured with respect to the anchor branch.
A slow timer controls the work and sleep intervals of both branches, with the remaining two sensors setting the work and sleep durations, respectively (Sec.~\ref{sec:tagdesign}).
Different tags are assigned fundamental frequencies that keep the spectral lines used for decoding separate (Sec.~\ref{sec:tag_frequencies}).
We refer to the five sensor connections as the $W$, $T_{\mathrm{work}}$, $T_{\mathrm{sleep}}$, $\delta$, and $\varphi$ \emph{inputs}, each named after the signal \emph{property} it controls.

\noindent\textbf{Self-Referenced Demodulation.}
The receiver first identifies each tag by its fundamental frequency.
Then, the intervals in which a tag's spectral lines are present and absent give its work and sleep durations.
Within each work interval, the receiver recovers $W$ from the anchor spectral lines, and then $\delta$ and $\varphi$ by comparing the sensing spectral lines with the anchor spectral lines of the same tag.
Both sets of spectral lines experience the same wireless channel and the same unknown timing offset, so this comparison cancels both (Sec.~\ref{sec:decoder}).
Finally, the receiver maps each recovered property back to the corresponding \emph{sensor output}, i.e., the sensor's resistance, capacitance, or voltage, using the relationships given in Sec.~\ref{sec:tagdesign}.

%% file: Sec.4-TagDesign.tex
\section{TIMBRE ENCODING DESIGN}
\label{sec:tagdesign}

We first design the two branches in Fig.~\ref{fig:overview} to occupy separate spectral lines (Sec.~\ref{sec:branch_separation}).
Then, we show how sensors directly control the pulse width and the work and sleep durations to encode three readings (Sec.~\ref{sec:tag_timing}), the relative delay to encode a fourth (Sec.~\ref{sec:tag_delay}), and the relative phase to encode a fifth (Sec.~\ref{sec:tag_reflection}).
Finally, we assign each tag a fundamental frequency for concurrent readout (Sec.~\ref{sec:tag_frequencies}).

\subsection{Separating the Two Branches}
\label{sec:branch_separation}

\begin{figure}[t]
    \centering
    \includegraphics[width=\linewidth]{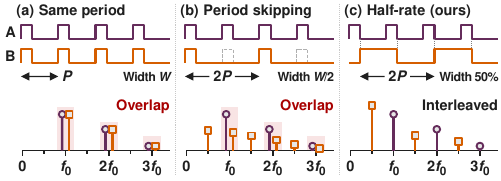}
    \caption{Separating the anchor (A) and sensing (B) branches: switching waveforms and their spectra.}
    \label{fig:branch_separation}
\end{figure}

To use delay and phase for sensing, we encode them on the sensing branch relative to the anchor branch.
This requires the receiver to observe the reflections of the two branches separately.
However, the two branches share one antenna, so their reflections arrive as a superposed signal.
If both branches use the same switching waveform with period $P$, their spectral lines overlap at integer multiples of $f_0$ (Fig.~\ref{fig:branch_separation}(a)).

The sensing branch therefore needs spectral lines at frequencies that the anchor branch does not occupy.
Skipping sensing modulation every other period doubles the period of the sensing waveform to $2P$ and adds spectral lines at half-integer multiples of $f_0$ (Fig.~\ref{fig:branch_separation}(b)).
However, its spectral lines at integer multiples of $f_0$ remain at half their original amplitudes, so the anchor spectral lines still contain contributions from the sensing branch.
Note that the sensing spectral lines at integer multiples of $f_0$ are the even-order harmonics of the sensing fundamental $f_0/2$, which vanish at a 50\% pulse width by Eq.~\eqref{eq:background_fourier}.
We therefore use a sensing waveform with period $2P$ and a 50\% pulse width, leaving its spectral lines only at $f_0/2, 3f_0/2, 5f_0/2, \ldots$ (Fig.~\ref{fig:branch_separation}(c)).
We implement this \emph{half-rate modulation} with a T flip-flop that toggles at each falling edge of the anchor waveform.
Although changing $W$ shifts the falling edges within each anchor period, successive falling edges remain $P$ apart.
The sensing waveform therefore retains its period of $2P$ and 50\% pulse width as $W$ varies.

Next, we describe how the switching waveforms and reflection coefficients determine the two branches' spectral lines.
A sensor delays each edge of the sensing waveform by $\delta P$ relative to the anchor falling edge that triggers it, where $\delta$ is the \emph{relative delay} normalized to $P$ (Sec.~\ref{sec:tag_delay}).
We set $t=0$ at the rising edge of an anchor pulse whose falling edge triggers a rising edge of the sensing waveform.
The anchor waveform therefore falls at $t=WP$, and the sensing waveform rises at $t=(W+\delta)P$.
Applying Eq.~\eqref{eq:background_fourier}, the complex amplitudes of the two branches' spectral lines at the tag during a work interval are
\begin{align}
    S_A(mf_0)
    &= \Delta\Gamma_A\frac{\sin(\pi mW)}{\pi m}
       e^{-j\pi mW},
    \label{eq:tag_anchor}\\
    S_B\!\left(\left(k-\tfrac12\right)f_0\right)
    &= \Delta\Gamma_B\frac{1}{j\pi(2k-1)}
       e^{-j\pi(2k-1)(W+\delta)},
    \label{eq:tag_sensing}
\end{align}
where $m,k=1,2,\ldots$.
Here, $\Delta\Gamma_A$ and $\Delta\Gamma_B$ denote the differences between the reflection coefficients of the two switch states in the anchor and sensing branches, respectively.

\subsection{Controlling Pulse Width and Work/Sleep Durations}
\label{sec:tag_timing}

\systemname\ encodes three sensor readings at two time scales.
One sensor sets the anchor pulse width $W$, and two others set the work duration $T_{\mathrm{work}}$ and the sleep duration $T_{\mathrm{sleep}}$.

\begin{figure}[t]
    \centering
    \includegraphics[width=\linewidth]{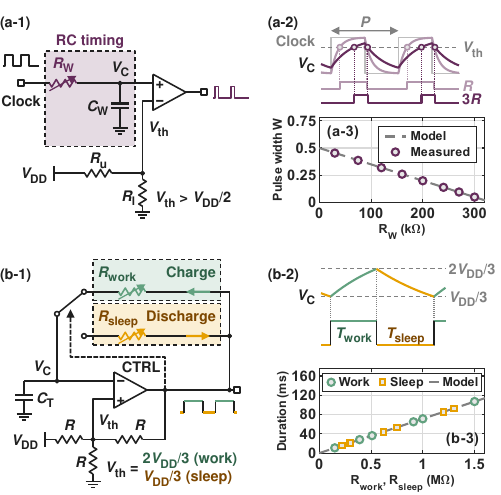}
    \caption{Sensor-controlled timing for (a) the pulse width and (b) the work and sleep durations. (a-1) and (b-1): timing circuits; (a-2) and (b-2): their waveforms; (a-3) and (b-3): theoretical model and measured results.}
    \label{fig:tag_timing}
\end{figure}

\noindent\textbf{Pulse Width.}
The shared clock fixes the anchor period $P$ and drives the timing capacitor $C_W$ through the sensor resistance $R_W$ (Fig.~\ref{fig:tag_timing}(a-1)).
$C_W$ charges after each rising edge of the clock and discharges after each falling edge.
A comparator generates the anchor waveform by comparing the capacitor voltage $V_C$ with a threshold $V_{\mathrm{th}}$ set by a resistor divider.
Its output is high while $V_C$ exceeds $V_{\mathrm{th}}$.
We set $V_{\mathrm{th}}$ above half the supply voltage $V_{\mathrm{DD}}$, so a larger $R_W$ shortens the time above the threshold and narrows the anchor pulse (Fig.~\ref{fig:tag_timing}(a-2)).
This also keeps $W$ below 0.5, which the receiver needs because $W$ and $1-W$ yield identical harmonic magnitudes (Eq.~\eqref{eq:background_fourier}).
The resulting pulse width is
\begin{equation}
    W=0.5-\kappa_W \bm{R_W} C_W f_0,
    \label{eq:tag_duty_cycle}
\end{equation}
where $\kappa_W=\ln(R_l/R_u)>0$, with $R_u$ and $R_l$ the upper and lower resistors of the divider.
Fig.~\ref{fig:tag_timing}(a-3) shows that the measured pulse width $W$ decreases linearly from 0.45 to 0.05 as the sensor resistance $R_W$ increases.

\noindent\textbf{Work and Sleep Durations.}
Like many low-power backscatter tags and sensing nodes~\cite{vu2023etag,katanbaf2021multiscatter,ding2026serena,jung2019dutycycle}, the tag alternates between work and sleep intervals to reduce its average power.
We observe that the durations of these intervals can themselves carry sensor readings: they set when the tag's spectral lines appear and disappear, without changing the spectral lines within each work interval.
To set the two durations independently, an analog switch routes the slow timer's capacitor $C_T$ through a different sensor resistor in each interval (Fig.~\ref{fig:tag_timing}(b-1)).
A comparator compares the capacitor voltage $V_C$ with a threshold set by a resistor divider, and its output drives the analog switch.
The output also feeds back to the divider, so the threshold is $2V_{\mathrm{DD}}/3$ while the output is high and $V_{\mathrm{DD}}/3$ while it is low.
During work, the output is high, and $C_T$ charges through $R_{\mathrm{work}}$ until $V_C$ reaches $2V_{\mathrm{DD}}/3$.
The output then goes low, which disables the oscillator and both RF switch drivers and selects the discharge path.
During sleep, $C_T$ discharges through $R_{\mathrm{sleep}}$ until $V_C$ falls to $V_{\mathrm{DD}}/3$.
The output then returns high and starts the next work interval (Fig.~\ref{fig:tag_timing}(b-2)).
These thresholds give
\begin{equation}
    \begin{aligned}
        T_{\mathrm{work}}&=\bm{R_{\mathrm{work}}} C_T\ln 2,\\
        T_{\mathrm{sleep}}&=\bm{R_{\mathrm{sleep}}} C_T\ln 2.
    \end{aligned}
    \label{eq:tag_work_sleep}
\end{equation}
The measured work and sleep durations follow the same linear relation with their respective resistances, spanning about 10 to 100\,ms (Fig.~\ref{fig:tag_timing}(b-3)).
Each work--sleep cycle carries a reading from all five inputs, so the tag updates its readings every $T_{\mathrm{work}}+T_{\mathrm{sleep}}$.
For given sensor resistances, the update interval can be adjusted by changing $C_T$.

\subsection{Controlling Relative Delay}
\label{sec:tag_delay}

\systemname\ encodes a fourth sensor reading in the relative delay between the two branches.
Each falling edge of the anchor waveform triggers an edge of the sensing waveform after a sensor-controlled delay $\tau=\delta P$, where $\delta$ is the relative delay normalized to the anchor period $P$.
By Eq.~\eqref{eq:tag_sensing}, this delay rotates the $k$-th sensing spectral line by $2\pi(k-\tfrac12)\delta$, a phase that grows linearly across the sensing spectral lines, while leaving their magnitudes unchanged.

\begin{figure}[t]
    \centering
    \includegraphics[width=\linewidth]{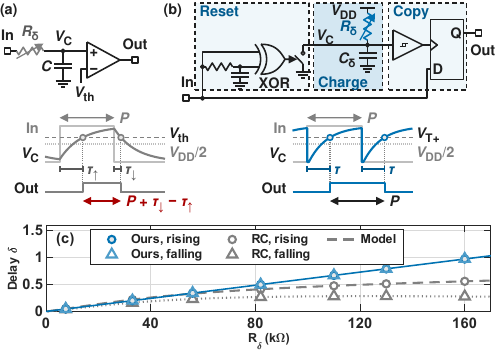}
    \caption{Sensor-controlled relative delay. (a) An RC filter with a comparator delays the rising and falling edges unequally. (b) Our circuit times both edges with the same charging process. (c) Measured rising- and falling-edge delays of the two designs.}
    \label{fig:tag_delay}
\end{figure}

To keep the two branches spectrally separate, we must delay the rising and falling edges of the sensing waveform by the same amount.
If the two edges are delayed by $\tau_\uparrow$ and $\tau_\downarrow$, the high-level duration becomes $P+\tau_\downarrow-\tau_\uparrow$.
Any mismatch moves the pulse width away from 50\% and brings the even-order harmonics of the sensing waveform back onto the anchor spectral lines.
A straightforward design, an RC filter followed by a comparator (Fig.~\ref{fig:tag_delay}(a)), does not meet this requirement.
It times the rising edge by charging the capacitor up to the comparator threshold and the falling edge by discharging it down to the threshold, so the two delays match only when the threshold sits exactly at $V_{\mathrm{DD}}/2$.
Even then, its range is limited.
The capacitor voltage varies between two values centered on the threshold $V_{\mathrm{DD}}/2$, with each rise or fall lasting $P$.
Since RC charging and discharging are faster at the start, the first half of each voltage change takes less than $P/2$, limiting $\delta$ to below 0.5.

Our idea is to time both edges with the same charging process, started from the same voltage (Fig.~\ref{fig:tag_delay}(b)).
Each transition of the T flip-flop output triggers a short pulse that fully discharges the timing capacitor.
When the pulse ends, the capacitor charges through the sensor resistance $R_\delta$ until its voltage reaches the Schmitt trigger's upper threshold $V_{T+}$.
At that moment, the Schmitt trigger clocks a D flip-flop, which copies the T flip-flop output to the sensing RF switch.
The charging time thus sets when the output changes, and the copied level sets its direction.
Both edges therefore see the same delay, and a shift in $V_{T+}$ moves both by the same amount.
Because each charge starts from the same reset voltage, the delay is limited only by the next transition of the T flip-flop output.
These transitions are $P$ apart, so the relative delay can span $0<\delta<1$.

The resulting relative delay is
\begin{equation}
    \delta=\left(t_{\mathrm{pulse}}+\kappa_\delta \bm{R_\delta} C_\delta+t_{\mathrm{logic}}\right)f_0,
    \label{eq:tag_delay}
\end{equation}
where $t_{\mathrm{pulse}}$ is the reset pulse duration, $C_\delta$ is the timing capacitance, $\kappa_\delta=\ln\bigl(V_{\mathrm{DD}}/(V_{\mathrm{DD}}-V_{T+})\bigr)$, and $t_{\mathrm{logic}}$ is the subsequent logic propagation delay.
Fig.~\ref{fig:tag_delay}(c) shows the measured delays of the two designs, with the RC design's comparator threshold at $0.55V_{\mathrm{DD}}$.
As $R_\delta$ increases, the rising- and falling-edge delays of the RC design move apart and stop increasing.
Those of our circuit remain closely matched as $\delta$ increases linearly from 0.05 to 0.97.

\begin{figure}[t]
    \centering
    \includegraphics[width=\linewidth]{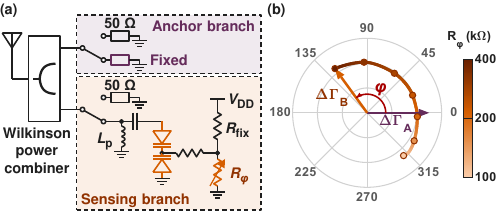}
    \caption{Sensor-controlled relative phase. (a) The circuit. (b) Measured $\Delta\Gamma_B$ at different $R_\varphi$; $\varphi$ is its angle from $\Delta\Gamma_A$.}
    \label{fig:tag_reflection}
\end{figure}

\subsection{Controlling Relative Phase}
\label{sec:tag_reflection}

The fifth sensor shifts the phase of the sensing spectral lines by tuning the load impedance.
A direct way is to use the sensor itself as the RF load~\cite{li2025impedance}.
However, a resistive sensor's RF impedance can differ substantially from the DC resistance listed in the datasheet~\cite{bhat2024zensetag}.
Using a new sensor model as the RF load would require characterizing its impedance at the carrier frequency over its full sensing range.

We therefore use a varactor as the load on the sensing branch and tune its reflection phase through the bias voltage.
A resistive sensor $R_\varphi$ and a fixed resistor $R_{\mathrm{fix}}$ form a voltage divider that sets this bias on the DC side (Fig.~\ref{fig:tag_reflection}(a)).
The bias voltage changes the junction capacitance of the varactor and hence the load impedance $Z$.
Since only a sensor's DC resistance sets the varactor bias, different sensors can use the same RF load circuit.
We connect two varactors in anti-series, which makes their effective capacitance less sensitive to the RF signal itself.
To extend the tunable phase range, we place an inductor $L_p$ in parallel with the varactor pair and choose its inductance so that the load resonates at the carrier frequency for a bias within the available range.
At a load port with reference impedance $Z_0$, the reflection coefficient is $\Gamma=(Z-Z_0)/(Z+Z_0)$.
The sensing RF switch connects the tunable load in its on state and an internal matched load in its off state.
The bias thus changes only $\Gamma_{B,\mathrm{on}}$ in $\Delta\Gamma_B=\Gamma_{B,\mathrm{on}}-\Gamma_{B,\mathrm{off}}$.
Since $\Delta\Gamma_B$ multiplies every sensing spectral line in Eq.~\eqref{eq:tag_sensing}, a change in its phase shifts all sensing spectral lines by the same angle.

The anchor RF switch connects a fixed load instead, so $\Delta\Gamma_A$ does not vary with any sensor and provides the phase reference.
We encode the fifth sensor reading in the directed angle from $\Delta\Gamma_A$ to $\Delta\Gamma_B$,
\begin{equation}
    \varphi=\angle\frac{\Delta\Gamma_B}{\Delta\Gamma_A}
           =\angle\Delta\Gamma_B-\angle\Delta\Gamma_A.
    \label{eq:tag_relative_response}
\end{equation}
To avoid phase ambiguity at the receiver, we limit the range of $\varphi$ to within $\pi$.
Fig.~\ref{fig:tag_reflection}(b) shows that the measured relative phase increases monotonically with $R_\varphi$ by $176^\circ$, giving each resistance a distinct phase over this range.

\subsection{Assigning Tag IDs}
\label{sec:tag_frequencies}

The anchor and sensing spectral lines of each tag interleave as described in Sec.~\ref{sec:branch_separation}.
Across tags, however, a harmonic of one tag can still fall on a spectral line used to decode another, even when their fundamental frequencies differ.

We therefore assign each tag a fundamental frequency that serves as its ID and keeps these decoding spectral lines clear of other tags' harmonics.
For tag $i$ with fundamental frequency $f_i$, the receiver uses the anchor spectral lines at $mf_i$ and the sensing spectral lines at $(k-\tfrac12)f_i$, with $m,k=1,\ldots,K$ ($K=5$ in our implementation).
To this end, for each decoding spectral line at frequency $f$, we require $|f-\ell f_j|>g_0+\epsilon f$ for every other tag $j$ and every positive integer or half-integer order $\ell$.

We reserve a fixed spacing of $g_0=100\,\mathrm{Hz}$ for the finite width of each spectral line and a margin $\epsilon f$ for relative oscillator drift \cite{ltc6906}, using $\epsilon=500\,\mathrm{ppm}$ in the implementation.
A greedy search over 10--150\,kHz, followed by a local search, finds \textbf{92} IDs that can operate concurrently, with this condition satisfied between any two of them.

%% file: Sec.5-Decoder.tex
\section{SELF-REFERENCED DEMODULATION}
\label{sec:decoder}
To read multiple tags concurrently, the receiver needs to identify each tag and recover all its sensor readings from the superposed signal.
The frequency assignment in Sec.~\ref{sec:tag_frequencies} allows it to separate the spectral lines of different tags.
To model the received spectral lines, we consider a tag with fundamental frequency $f_0$ during one of its work intervals.
Eqs.~\eqref{eq:tag_anchor} and~\eqref{eq:tag_sensing} describe its two sets of spectral lines at the tag, with time measured from the anchor rising edge chosen in Sec.~\ref{sec:branch_separation}.
Two effects change these spectral lines before they are observed at the receiver.
First, the wireless channel response $h$ (Sec.~\ref{sec:background}), which varies with distance and the environment, scales and rotates them.
The spectral lines used to decode a tag occupy a narrow band around the carrier.
When this band is much narrower than the channel's coherence bandwidth, we approximate the channel response across these lines by the same $h$~\cite{tse2005fundamentals}.
Second, the receiver processes each work interval over a sampling window whose start is not aligned with the tag's switching waveforms.
We define the \emph{timing offset} $t_0$ as the time from the window start to the anchor rising edge at $t=0$.
It is random in every work interval because the tags are not synchronized with the receiver.
A spectral line at frequency $f$ thus acquires a phase of $-2\pi ft_0$.
The received anchor and sensing spectral lines are therefore
\begin{gather}
    Y_A(mf_0)
    =h\Delta\Gamma_A
      \frac{\sin(\pi mW)}{\pi m}
      e^{-j2\pi m(\frac{t_0}{P}+\frac{W}{2})},
    \label{eq:dec_received_anchor}\\
    Y_B((k-\tfrac12)f_0)
    =h\Delta\Gamma_B\frac{1}{j\pi(2k-1)}
      e^{-j\pi(2k-1)(\frac{t_0}{P}+W+\delta)},
    \label{eq:dec_received_sensing}
\end{gather}
where $m=1,2,\ldots$ indexes the anchor spectral lines and $k=1,2,\ldots$ indexes the sensing spectral lines.

The receiver knows neither $h$ nor $t_0$, but both are common to all spectral lines of the same tag, so it can remove them by comparing the tag's spectral lines with one another.

Specifically, the receiver first identifies each tag and recovers its work and sleep durations by tracking the presence of its fundamental spectral line.
Within each work interval, it estimates the pulse width from the relative amplitudes of the anchor spectral lines, compares the phase slopes of the two branches to recover the relative delay, and then compensates for the waveform shape and timing to recover the relative phase.
These properties are then mapped to the corresponding sensor outputs using Eqs.~\eqref{eq:tag_duty_cycle}, \eqref{eq:tag_work_sleep}, and~\eqref{eq:tag_delay} and the measured relationship for $\varphi$.
The receiver converts each sensor output to the sensed quantity using the sensor's response curve.
Applying the same process to every identified tag recovers the readings from multiple tags in a single capture.

\subsection{Identifying Tags and Recovering Work/Sleep Durations}
\label{sec:dec_identification}

\begin{figure}[t]
    \centering
    \includegraphics[width=\linewidth]{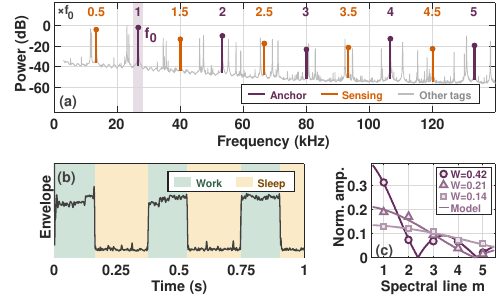}
    \caption{Decoding concurrent tags. (a) Spectrum of the superposed signal. (b) Envelope of a tag's fundamental spectral line. (c) Normalized anchor spectral-line amplitudes of three tags with different pulse widths $W$.}
    \label{fig:dec_identification}
\end{figure}
In Eqs.~\eqref{eq:dec_received_anchor} and~\eqref{eq:dec_received_sensing}, the positions of the spectral lines depend only on $f_0$.
Since the spectral lines of different tags do not overlap, the receiver identifies each tag by detecting its fundamental spectral line at $f_0$ (Fig.~\ref{fig:dec_identification}(a)).
This line also indicates when the tag is working.
It persists while the tag works and disappears when the tag enters sleep.
The receiver extracts the narrowband signal around $f_0$, whose envelope rises and falls with the work and sleep cycle (Fig.~\ref{fig:dec_identification}(b)).
The time from a rise to the following fall gives the work duration $T_{\mathrm{work}}$, and the time from that fall to the next rise gives the sleep duration $T_{\mathrm{sleep}}$.
Within each work interval, the receiver extracts the spectral lines $Y_A(mf_0)$ and $Y_B((k-\tfrac12)f_0)$ at the first $K$ integer and half-integer multiples of $f_0$ to recover the remaining properties.

\subsection{Recovering Pulse Width}
\label{sec:dec_duty_cycle}

Taking the magnitude of Eq.~\eqref{eq:dec_received_anchor}, the amplitude of the $m$-th anchor spectral line is $|h\Delta\Gamma_A|\cdot|\sin(\pi mW)|/(\pi m)$.
The unknown factor $|h\Delta\Gamma_A|$ is common to all anchor spectral lines, so it cancels in the ratio between the $m$-th and $n$-th spectral lines:
\begin{equation}
    \frac{|Y_A(mf_0)|}{|Y_A(nf_0)|}
    =\frac{n\,|\sin(\pi mW)|}{m\,|\sin(\pi nW)|},
    \label{eq:dec_duty_ratio}
\end{equation}
which depends only on $W$.
With $0<W<0.5$ (Sec.~\ref{sec:tag_timing}), these ratios determine $W$ uniquely.
With $K$ anchor spectral lines, the receiver finds the $W$ whose profile $|\sin(\pi mW)|/(\pi m)$ matches the measured amplitudes up to a common scale in the least-squares sense.
As shown in Fig.~\ref{fig:dec_identification}(c), the spectral lines of three concurrent tags follow the profiles of their own pulse widths once each tag's common factor is removed.

\subsection{Recovering Relative Delay}
\label{sec:dec-delay}

A time shift of a waveform introduces a phase shift that varies linearly with frequency.
The relative delay is therefore read from the phase slopes of the two sets of spectral lines.
Each spectral line accumulates all periods of a work interval, so the estimate holds at a low signal-to-noise ratio (SNR), as detailed in the ablation study in Sec.~\ref{sec:eval-ablation}.

\begin{figure}[t]
    \centering
    \includegraphics[width=\linewidth]{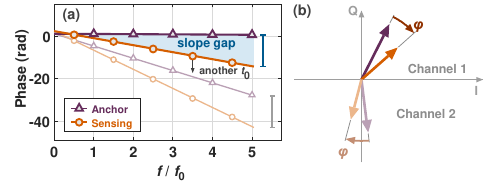}
    \caption{Recovering relative delay and relative phase. (a) Spectral-line phases in two work intervals. (b) $h\Delta\Gamma_A$ and $h\Delta\Gamma_B$ under two channels.}
    \label{fig:dec_delay}
\end{figure}

In Eqs.~\eqref{eq:dec_received_anchor} and~\eqref{eq:dec_received_sensing}, the phase of each set of spectral lines is linear in the normalized frequency $f/f_0$, except that $\sin(\pi mW)$ is negative for some $m$ and flips the corresponding anchor spectral lines by $\pi$.
After removing this sign using the recovered $W$, the anchor phases have a slope of $s_A=-2\pi(t_0/P+W/2)$ and the sensing phases a slope of $s_B=-2\pi(t_0/P+W+\delta)$.
The phases of $h$, $\Delta\Gamma_A$, and $\Delta\Gamma_B$ are constant across each set of spectral lines and do not affect these slopes.
Moving the start of the sampling window changes $t_0$ and shifts both phase slopes by the same amount, as illustrated in Fig.~\ref{fig:dec_delay}(a).
Subtracting the two slopes thus removes $t_0$ and, with $W$ obtained in Sec.~\ref{sec:dec_duty_cycle}, we can obtain the relative delay $\delta$:
\begin{equation}
    s_B-s_A=-2\pi\!\left(\delta+\frac{W}{2}\right)
    \;\Longrightarrow\;
    \delta=-\frac{s_B-s_A}{2\pi}-\frac{W}{2}.
    \label{eq:dec_relative_delay}
\end{equation}
Within each set, adjacent spectral lines are spaced by $f_0$, so each slope is determined modulo $2\pi$ and $\delta$ modulo 1, which is unique since $0<\delta<1$ (Sec.~\ref{sec:tag_delay}).
The receiver estimates the phase slope of each set from its $K$ spectral lines and computes $\delta$ from their difference using Eq.~\eqref{eq:dec_relative_delay}.

\subsection{Recovering Relative Phase}
\label{sec:dec_reflection}

The fifth property is the relative phase $\varphi=\angle(\Delta\Gamma_B/\Delta\Gamma_A)$ (Eq.~\eqref{eq:tag_relative_response}), the angle from $\Delta\Gamma_A$ to $\Delta\Gamma_B$.
Both sets of spectral lines carry the same unknown channel response $h$, so $h$ cancels when a sensing spectral line is divided by an anchor spectral line.
However, this ratio still contains factors determined by $W$, $\delta$, and $t_0$.
From the anchor slope $s_A$ estimated in Sec.~\ref{sec:dec-delay}, the receiver obtains the timing offset as $t_0/P=-s_A/(2\pi)-W/2$.
With $W$, $\delta$, and $t_0$ known, the receiver can calculate all factors multiplying $h\Delta\Gamma_A$ and $h\Delta\Gamma_B$ in Eqs.~\eqref{eq:dec_received_anchor} and~\eqref{eq:dec_received_sensing}.
Dividing Eq.~\eqref{eq:dec_received_sensing} by Eq.~\eqref{eq:dec_received_anchor} therefore gives
\begin{equation}
    {
    \frac{Y_B((k-\tfrac12)f_0)}{Y_A(mf_0)}
    =\frac{\Delta\Gamma_B}{\Delta\Gamma_A}\,G_{k,m},
    }
    \label{eq:dec_response_ratio}
\end{equation}
where $G_{k,m}$ is the product of these calculated factors for the $k$-th sensing spectral line divided by that for the $m$-th anchor spectral line.
Removing $G_{k,m}$ leaves $\Delta\Gamma_B/\Delta\Gamma_A$, whose angle is $\varphi$.
In practice, the receiver removes each spectral line's own calculated factor and combines the $K$ compensated values within each branch, averaging out the noise on individual spectral lines.
As shown in Fig.~\ref{fig:dec_delay}(b), $h\Delta\Gamma_A$ and $h\Delta\Gamma_B$ rotate and scale together across two captures with different channels, while the angle between them stays the same.

%% file: Evaluation.tex
\section{EVALUATION}\label{sec:eval}

\subsection{Implementation}\label{sec:eval-impl}

\begin{figure}[t]
    \centering
    \includegraphics[width=\linewidth]{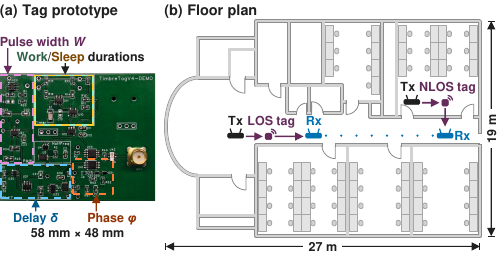}
    \caption{Implementation and experimental setup. (a) Tag prototype. (b) Floor plan.}
    \label{fig:impl_setup}
\end{figure}

\noindent\textbf{Tag Prototype.}
As shown in Fig.~\ref{fig:impl_setup}(a), we implement the tag on a 58\,mm $\times$ 48\,mm two-layer PCB with off-the-shelf analog components: an LTC6906 oscillator, a TLV7011 comparator for the pulse width, a TLV3691-based slow timer, ADG901 RF switches, an SCN-2-11+ Wilkinson power combiner, and BBY65 varactor diodes.

\noindent\textbf{Transceiver.}
A USRP N210 transmits a 915 MHz carrier through one panel antenna (Tx) and receives the backscattered signal through another (Rx) at a 5 MHz sampling rate.

\noindent\textbf{Sensor Types.}
A capacitive sensor can replace $C_W$ or $C_\delta$, a resistive sensor in each slow-timer path sets the corresponding duration, and the $\varphi$ input accepts either a resistive sensor through the voltage divider or a voltage-output sensor.
Appendix~\ref{sec:app_sensor} further describes how we connect sensors with different resistance ranges to each input.
In our implementation, we select sensors for several common physical quantities, including temperature, humidity, force, illuminance, and liquid level, and test multiple commercial sensor models for each quantity.
With work and sleep durations of 10--100\,ms, each tag updates its readings at 5--50\,Hz, which is sufficient for these quantities.

\noindent\textbf{Ground Truth.}
For the sensor-reading experiments, the five inputs connect to off-the-shelf sensors, and a commercial instrument next to each sensor provides the ground truth: a UNI-T UT332+ thermo-hygrometer, a RunesKee force gauge, an FNIRSI FPM-02 lux meter, and a ruler for liquid level.
For the resistance-measurement experiments, we use precision resistors measured with a digital multimeter.

\noindent\textbf{Experimental Setup.}
Experiments are conducted on one floor of a 27\,m $\times$ 19\,m office building (Fig.~\ref{fig:impl_setup}(b)).
In the line-of-sight (LOS) setting, the Tx antenna, the tag, and the Rx antenna are in the corridor; in the non-line-of-sight (NLOS) setting, the Tx antenna and the tag are in an office and the Rx antenna is in the corridor, behind a wall.
By default, five tags operate concurrently, 1.5\,m from the Tx antenna and 2\,m from the Rx antenna.

\noindent\textbf{Metrics.}
With sensors, we report the error between the recovered quantity $\hat{x}$ and the ground truth $x$: absolute for temperature, humidity, and liquid level, and relative for illuminance and force.
With resistors, we report the relative error of the recovered resistance, $|\hat{R}-R|/R$, called the \emph{measurement error} (\emph{Error} in the figures).

\subsection{Overall Performance}\label{sec:eval-overall}
\begin{figure*}[t]
  \centering
  \begin{minipage}[t]{0.595\textwidth}\centering\vspace{0pt}
    \includegraphics[width=0.3193\linewidth]{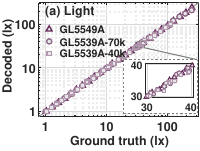}\hfill
    \includegraphics[width=0.3193\linewidth]{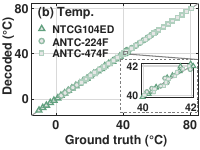}\hfill
    \includegraphics[width=0.3193\linewidth]{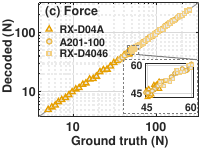}\\[3pt]
    \includegraphics[width=0.3193\linewidth]{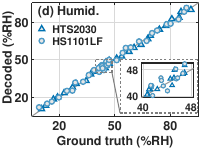}\hfill
    \includegraphics[width=0.3193\linewidth]{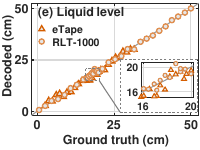}\hfill
    \includegraphics[width=0.3193\linewidth]{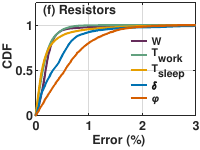}
    \caption{Overall accuracy. (a)--(e) Decoded vs.\ ground-truth values of the five sensed quantities. (f) CDF of relative resistance error.}\label{fig:overall}
  \end{minipage}\hfill
  \begin{minipage}[t]{0.3925\textwidth}\centering\vspace{0pt}
    \includegraphics[width=\linewidth]{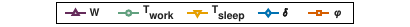}\\[-1.6pt]
    \includegraphics[width=0.4841\linewidth]{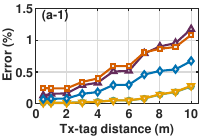}\hfill
    \includegraphics[width=0.4841\linewidth]{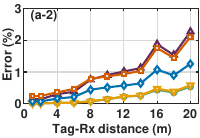}\\[3pt]
    \includegraphics[width=0.4841\linewidth]{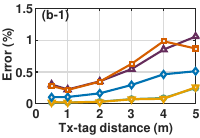}\hfill
    \includegraphics[width=0.4841\linewidth]{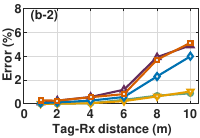}
    \caption{Impact of Tx--tag (-1) and tag--Rx (-2) distance in (a) LOS and (b) NLOS.}\label{fig:distance}
  \end{minipage}
\end{figure*}

\textbf{Sensor Reading Accuracy.}
We first evaluate \systemname's accuracy in recovering five sensed quantities from a single tag.
The $W$, $T_{\mathrm{work}}$, $T_{\mathrm{sleep}}$, $\delta$, and $\varphi$ inputs connect to light, temperature, force, humidity, and liquid-level sensors, respectively.
Fig.~\ref{fig:overall}(a)--(e) show that the recovered values closely follow the ground truth across different sensor models.
The median relative errors are 1.4--1.6\% for illuminance and 1.1--2.9\% for force.
For temperature, humidity, and liquid level, the median absolute errors are 0.08--0.11\,$^\circ$C, 1.0--1.2\,\%RH, and 0.49--0.58\,cm, respectively.
These results demonstrate that \systemname\ supports diverse sensors through its five inputs while preserving the accuracy of their readings.
We further evaluate resistance recovery using precision resistors.
Fig.~\ref{fig:overall}(f) plots the cumulative distribution of the relative resistance error.
The median errors are 0.19\%, 0.13\%, 0.12\%, 0.33\%, and 0.55\% for the $W$, $T_{\mathrm{work}}$, $T_{\mathrm{sleep}}$, $\delta$, and $\varphi$ inputs, respectively.
The 90th-percentile error remains below 1.4\% for all five inputs across their full ranges.

\noindent\textbf{Independence across Inputs.}\label{sec:eval-independence}
To evaluate independence across inputs, we sweep each input in turn while keeping the other four fixed.
Fig.~\ref{fig:indep_matrix} summarizes the results in a \emph{cross-sensitivity matrix}, where each column represents the swept input and each row represents a decoded property.
Each off-diagonal entry gives the magnitude of the fitted change in that property over the input sweep, expressed as a percentage of the property's full-scale range.
The diagonal entries are set to 100 as a reference for the intended input--property pairs.
The results show that all off-diagonal entries are at most 0.14\%.
The five inputs can therefore be read independently.

\subsection{Impact of Practical Factors}\label{sec:eval-factors}
We next evaluate how practical factors affect \systemname, including the Tx--tag and tag--Rx distances, the fundamental frequency assigned to a tag, the number of concurrent tags, the temperature, and environmental dynamics.
\begin{figure*}[t]
  \begin{minipage}[b]{0.19\textwidth}\centering
    \includegraphics[width=\linewidth]{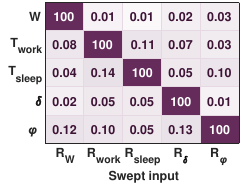}
    \caption{Independence across inputs.}\label{fig:indep_matrix}
  \end{minipage}\hfill
  \begin{minipage}[b]{0.19\textwidth}\centering
    \vbox to 2.62cm{\hbox{\includegraphics[width=\linewidth]{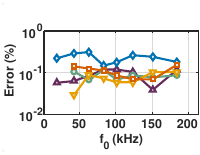}}\vss}
    \caption{Impact of $f_0$.}\label{fig:cond_f0}
  \end{minipage}\hfill
  \begin{minipage}[b]{0.19\textwidth}\centering
    \vbox to 2.62cm{\hbox{\includegraphics[width=\linewidth]{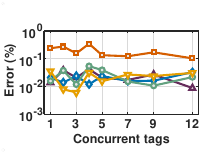}}\vss
      \hbox to \linewidth{\hss\includegraphics[width=2.0658\linewidth]{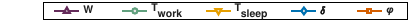}}\vskip 64.0pt}
    \caption{Impact of concurrent tag count.}\label{fig:cond_concurrency}
  \end{minipage}\hfill
  \begin{minipage}[b]{0.19\textwidth}\centering
    \vbox to 2.62cm{\hbox{\includegraphics[width=\linewidth]{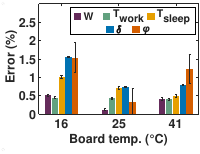}}\vss}
    \caption{Impact of temperature.}\label{fig:cond_temperature}
  \end{minipage}\hfill
  \begin{minipage}[b]{0.19\textwidth}\centering
    \vbox to 2.62cm{\hbox{\includegraphics[width=\linewidth]{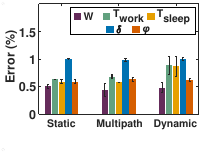}}\vss}
    \caption{Impact of environments.}\label{fig:cond_environment}
  \end{minipage}
\end{figure*}

\noindent\textbf{Impact of Distance.}
We vary the Tx--tag and tag--Rx distances under LOS and NLOS conditions, fixing the other distance at 2\,m.
As shown in Fig.~\ref{fig:distance}, all five inputs achieve median errors below 1\% under LOS conditions at Tx--tag distances up to 9\,m and tag--Rx distances up to 10\,m.
The errors generally increase with distance as the received backscatter signal weakens.
The NLOS results in Fig.~\ref{fig:distance} show that all five errors remain below 1\% at distances up to 4\,m in both sweeps.
At a tag--Rx distance of 10\,m, the largest median error increases from 0.90\% in LOS to 5.12\% in NLOS.

\noindent\textbf{Impact of the Fundamental Frequency.}
We test eight tags with fundamental frequencies from 17.9 to 184.4\,kHz.
Fig.~\ref{fig:cond_f0} shows that the median errors of all five inputs remain below 0.32\% at all tested frequencies, so the frequency assigned to a tag has no obvious impact on its sensing accuracy.

\noindent\textbf{Impact of the Number of Concurrent Tags.}
We vary the number of concurrently operating tags from 1 to 12.
As shown in Fig.~\ref{fig:cond_concurrency}, the median errors of all five inputs remain below 0.36\% at all tag counts.

\noindent\textbf{Impact of Temperature.}
Analog components on the tag, such as the oscillator, may drift with temperature, so we evaluate how the readings change with the board temperature.
We keep the inputs fixed and evaluate the tag at board temperatures of 16, 25, and 41\,$^\circ$C, using an ice pack for cooling and a heat pack for heating.
Fig.~\ref{fig:cond_temperature} shows the mean errors: all five stay below 1.6\% across the three temperatures without any temperature compensation.

\noindent\textbf{Impact of Environments.}
We further evaluate \systemname\ in three conditions: an open room (Static), a room densely furnished with tables and chairs (Multipath), and the furnished room with people walking through the sensing area (\mbox{Dynamic}).
Fig.~\ref{fig:cond_environment} shows similar errors across the three environments.
The errors of the $T_{\mathrm{work}}$ and $T_{\mathrm{sleep}}$ inputs show greater variation in the dynamic environment, but their means remain close to those in the static environment.

\subsection{Ablation Study}\label{sec:eval-ablation}
We next examine how three design choices contribute to the performance: half-rate modulation, the number of spectral lines used in decoding, and spectral-phase delay estimation.

\begin{figure*}[t]
  \includegraphics[width=0.19\textwidth]{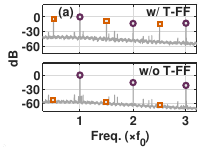}\hfill
  \includegraphics[width=0.19\textwidth]{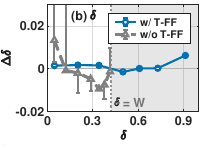}\hfill
  \includegraphics[width=0.19\textwidth]{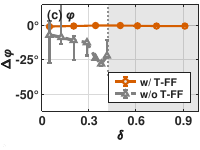}\hfill
  \includegraphics[width=0.19\textwidth]{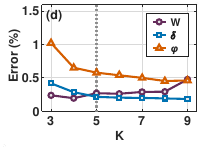}\hfill
  \includegraphics[width=0.19\textwidth]{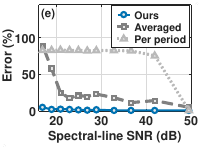}
  \caption{Ablation study. (a)--(c) With and without the T flip-flop (T-FF): spectrum and errors of $\delta$ and $\varphi$. (d) Number of spectral lines per branch $K$. (e) Delay estimation: ours vs.\ time-domain edge detection.}\label{fig:ablation}
\end{figure*}

\noindent\textbf{Half-Rate Modulation.}
We bypass the T flip-flop so that both branches switch at the same rate, and decode the signal by jointly fitting the integer harmonics.
The half-integer spectral lines thus disappear and the two branches overlap on the integer harmonics (Fig.~\ref{fig:ablation}(a)), which causes two problems.
First, $\delta$ and $\varphi$ can no longer be read independently: the recovered $\varphi$ shifts with $\delta$ by up to 28$^\circ$, compared with less than 1$^\circ$ with half-rate modulation (Fig.~\ref{fig:ablation}(c)), and for $\delta\le 0.125$, where the two branches are nearly in phase, the recovered $\delta$ has a standard deviation of 0.18--0.25.
Second, the range of $\delta$ shrinks to $\delta<W$, because the input transitions of the delay circuit are now as close as $WP$ (excluding the shaded region in Fig.~\ref{fig:ablation}(b)), whereas half-rate modulation recovers $\delta$ up to 0.92.
Half-rate modulation thus separates the two branches at the receiver and extends the range of $\delta$.

\noindent\textbf{Number of Spectral Lines.}
We vary $K$, the number of spectral lines the receiver uses from each branch (Sec.~\ref{sec:tag_frequencies}).
As shown in Fig.~\ref{fig:ablation}(d), increasing $K$ from 3 to 5 roughly halves the median errors of the $\delta$ and $\varphi$ inputs.
Increasing $K$ further to 9 brings only marginal improvement.
Meanwhile, the error of the $W$ input starts to rise at large $K$, because higher-order anchor spectral lines are weaker and their noisier amplitudes degrade the pulse-width fit.
We therefore select $K=5$, which captures most of the gain without increasing the error of  $W$.

\noindent\textbf{Spectral-Phase Delay Estimation.}
We replace the delay estimator with two time-domain edge-detection methods and keep the rest of the decoding unchanged.
The first detects edges from differences between I/Q samples~\cite{lfbackscatter,xie2024enabling} and measures the delay in each period.
The second aligns the waveform periods within each work interval~\cite{arthaber2015spread}, averages them, and then detects the edges in the averaged waveform.
We vary the spectral-line SNR, i.e., the energy of a tag's fundamental spectral line over the noise energy in the same bins, by adjusting the transmit power.
As Fig.~\ref{fig:ablation}(e) shows, detecting the edges in every period works only at high SNR: its error exceeds 75\% once SNR drops to 42\,dB.
Below about 23\,dB, the measurement error increases more rapidly for edge detection on the averaged waveform than for spectral-phase estimation.
At 21\,dB, spectral-phase estimation yields a median error of 2.6\%, versus 18.6\% for edge detection on the averaged waveform.
Edge detection on the averaged waveform relies only on the few samples around each edge, so the edges become difficult to locate at low SNR.
In contrast, spectral-phase estimation derives the delay from the phases of multiple spectral lines computed from all samples of the work interval, and thus remains effective at low SNR.

\subsection{Power Consumption}\label{sec:eval-power}
Table~\ref{tab:power} lists the power of the tag during work intervals at two fundamental frequencies.
We measure the power consumption of the PCB prototype with a Qoitech Otii and estimate tag power for the ASIC design using ngspice with TSMC 65\,nm LP CMOS models.
The tag consumes 37.9--94.5\,$\mu$W on the PCB and 0.50--0.95\,$\mu$W for the ASIC, including the sensing resistors.
In deployment, each tag alternates between work and sleep, so its average power can be further reduced.

\begin{table}[t]
  \centering
  \caption{Tag power breakdown during \emph{work intervals}.}
  \label{tab:power}
  \vspace{-6pt}
  \small
  \setlength{\aboverulesep}{1pt}\setlength{\belowrulesep}{1.5pt}\renewcommand{\arraystretch}{0.92}
  \begin{tabular*}{\linewidth}{@{\extracolsep{\fill}}l rr rr@{}}
    \toprule
     & \multicolumn{2}{c}{PCB ($\mu$W)} & \multicolumn{2}{c}{ASIC ($\mu$W)} \\
    \cmidrule(lr){2-3} \cmidrule(l){4-5}
    $f_0$ (kHz) & 10 & 130 & 10 & 130 \\
    \midrule
    Oscillator                    & 17.2 & 22.9 & 0.124 & 0.163 \\
    Pulse-width shaping           & 10.1 & 13.0 & 0.011 & 0.036 \\
    Half-rate flip-flop           & 0.7  & 9.0  & 0.001 & 0.012 \\
    Delay                         & 3.6  & 16.1 & 0.012 & 0.040 \\
    RF switches                   & 0.4  & 0.4  & 0.016 & 0.088 \\
    Slow timer and bias           & 0.3  & 0.3  & 0.054 & 0.055 \\
    \midrule
    Circuit subtotal              & 32.2 & 61.5 & 0.219 & 0.393 \\
    Sensing resistors             & 5.7  & 33.0 & 0.276 & 0.556 \\
    \midrule
    \textbf{Total}                & \textbf{37.9} & \textbf{94.5} & \textbf{0.495} & \textbf{0.949} \\
    \bottomrule
  \end{tabular*}
\end{table}
\subsection{Case Studies}\label{sec:eval-case}

\begin{figure*}[t]
  \begin{minipage}[t]{0.4763\textwidth}\centering
    \includegraphics[width=\linewidth]{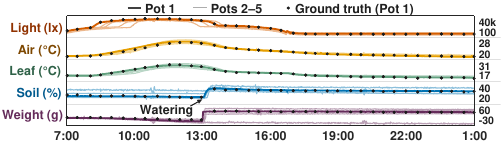}%
    \caption{Potted plant monitoring: readings of five pots over 18 hours, with the value range of each row on the right.}\label{fig:case_plant}
  \end{minipage}\hfill
  \begin{minipage}[t]{0.4763\textwidth}\centering
    \includegraphics[height=2.5cm]{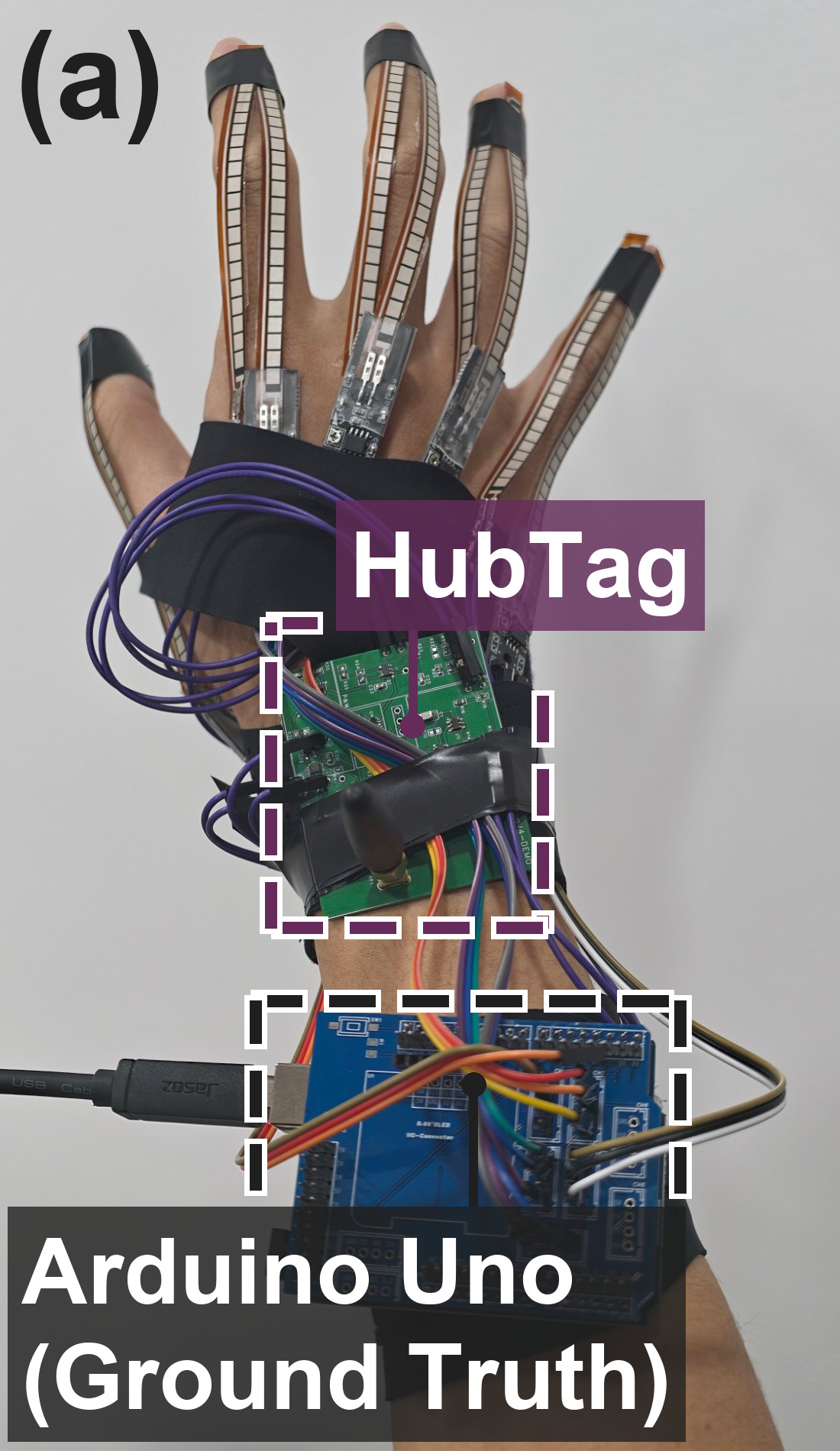}\hfill
    \includegraphics[width=0.399\linewidth]{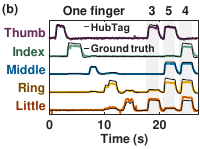}\hfill%
    \includegraphics[width=0.399\linewidth]{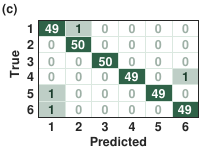}%
    \caption{Hand gesture recognition. (a) Setup. (b) Normalized bending values of five fingers; the numbers on top mark gestures. (c) Confusion matrix.}\label{fig:case_hand}
  \end{minipage}
\end{figure*}

Finally, we demonstrate \systemname\ in two case studies: monitoring potted plants and recognizing hand gestures~\cite{wang2018multitouch,zheng2019widar3,ji2023wifi3d,wang2024poseacoustic,zhang2023ochid,park2021sign,khanna2024handblind,wu2021echowrite}.

\noindent\textbf{Potted Plant Monitoring.}
We place five potted plants at different positions on a balcony and attach one \systemname\ tag to each pot.
Each tag reads five sensors for illuminance, air temperature, leaf temperature, soil moisture, and pot weight.
We read all five tags once per minute over 18 hours, from 07:00 to 01:00 the next day.
For Pot~1, we use separate instruments to obtain the ground truth measurements every 30 minutes.
We report each pot's weight relative to its value at the start of the experiment.

As shown in Fig.~\ref{fig:case_plant}, leaf and air temperatures rise during the day and fall toward evening.
Starting at 13:00, we water Pots~1--4.
In each watered pot, the weight rises as water is added, and the soil moisture rises shortly afterward.
Across these changes, the five wireless readings for Pot~1 follow the same trends as the ground truth.

\noindent\textbf{Hand Gesture Recognition.}
Recognizing a hand gesture requires reading the bending of all five fingers at the same time.
In this case study, one tag worn on the wrist reads a flex sensor on each finger, and we use its five readings to recognize six static gestures.
Each 4.5-inch flex sensor lies along the back of the finger, and its resistance increases as the finger bends (Fig.~\ref{fig:case_hand}(a)).
Next to it, a second, identical sensor connects to an Arduino Uno, whose wired reading serves as the ground truth.
The gestures are numbered 1--6 (one, peace, three, thumbs-up, rock, and finger gun).
Fig.~\ref{fig:case_hand}(b) shows the wireless and wired readings as each finger bends in turn, followed by gestures 3, 5, and 4.
As can be seen, the reading of each finger rises and falls together with its ground truth, and only the readings of the bent fingers change.
With IRB approval, we perform each gesture 50 times over five sessions.
For each repetition, we average each finger's wireless reading over the gesture and normalize it between that finger's open-hand and fist readings.
The resulting five values form the input to the classifier.
A multilayer perceptron with a single hidden layer of 12 units correctly classifies 296 of 300 trials (98.67\%) when trained on four of the five sessions and tested on the remaining one in turn (Fig.~\ref{fig:case_hand}(c)).

%% file: RelatedWork.tex
\section{RELATED WORK}\label{sec:related_work}

\noindent\textbf{Single-Sensor Backscatter Tags.}
A large body of work turns the tag itself into a sensor: the sensed quantity alters the tag's RF response, and the reader infers it from the phase or strength of the received signal~\cite{rtsense,wang2020soil,sun2024gastag,rfeats,livetag,wiforce,rftactrix,li2024cyclops,pan2025cgmm,wang2026metatap,wang2026soilnutri,sun2024rfegg,nolan2023keystub,wang2020tagbreathe,zheng2018red}.
Other systems connect tags with external sensors and let the sensor output directly set one property of the reflected signal, e.g., its amplitude~\cite{batteryfreephone}, pulse width~\cite{hdvideo}, frequency~\cite{ranganathan2018rfbandaid,bletsas,fastloc,tagmic}, or phase~\cite{na2023leggiero,satori,bhat2024zensetag}.
However, all these designs carry one reading per tag, so measuring several quantities at one location requires several tags.
In contrast, {\systemname} delivers multiple sensor readings on one tag.
Moreover, to separate sensor responses from channel effects, some systems place a reference tag next to the sensing tag~\cite{sun2024gastag,rftactrix}, adding another tag at each sensing location.
ZenseTag~\cite{bhat2024zensetag} shares one antenna between the sensing and reference chips, but requires an additional RFID chip for the reference and reads the two chips in separate time slots.
{\systemname} instead reuses its anchor branch, which already carries the tag ID and a sensor reading, as the reference and observes both branches simultaneously on separate spectral lines, requiring neither a reference tag nor a dedicated chip.

\noindent\textbf{Multi-Sensor Backscatter Tags.}
Several designs read multiple sensors from one tag.
WISP~\cite{yeager2008wisp,sample2008wisp} digitizes the sensor outputs with an MCU and an ADC.
Microphone Array Backscatter~\cite{micarray} removes the ADC and streams multiple audio tracks from one tag, but it is designed for microphones and polls the tracks in turn with a costly FPGA.
Matrix~\cite{li2026matrix} converts each sensor output into a PWM waveform and combines them with binary weights into one voltage stream.
However, all these designs multiplex the readings into one stream on the tag, which incurs power and hardware overhead, and none of them reads multiple tags concurrently.
{\systemname} removes this multiplexing stage by letting each sensor directly control a different property of the reflected signal, which keeps the tag at the $\mu$W level and allows one receiver to read multiple tags concurrently.

\noindent\textbf{Concurrent Backscatter.}
Many efforts have been made to read backscatter tags concurrently, either by decoding the collided signals at the reader~\cite{buzz,lfbackscatter,bigroup,fliptracer,hubble,jiang2018canon} or by designing tags whose backscattered signals are inherently separable~\cite{netscatter,ofdmabackscatter,digiscatter,willow,quinid,hawkeye,xie2024enabling,ren2023prism,xu2022retromumimo}.
However, each tag in these systems delivers only its ID, data bits, or a quantity inferred from its channel, such as its location or motion~\cite{liang2023rfchord,jiang2018orientation}.
In contrast, each tag in {\systemname} delivers multiple sensor readings in addition to its ID, and tags remain separable whatever their sensors read.

%% file: Conclusion.tex
\section{CONCLUSION}\label{sec:conc}

This paper presents \systemname, an ultra-low-power backscatter tag that connects multiple off-the-shelf sensors and supports concurrent readout of many such tags.
Timbre encoding lets each sensor directly set a different property of the reflected square wave, which eliminates a separate sampling and multiplexing stage and leaves the tag ID unchanged.
At the receiver, self-referenced demodulation separates concurrent tags by frequency and recovers each tag's readings relative to its own spectral lines, canceling the common channel effect.
Experiments demonstrate accurate readout of five sensors per tag, concurrent operation of 12 tags, and $\mu$W-level power consumption.
We further demonstrate \systemname\ in potted-plant monitoring and hand gesture recognition.
More broadly, \systemname\ opens a new path for backscatter sensing, extending battery-free sensing to applications that jointly measure multiple physical quantities at many locations.

%% file: Appendix.tex
\section*{APPENDIX}

\section{MATCHING SENSORS TO THE INPUTS}\label{sec:app_sensor}

Each input of \systemname\ reads a single resistive or capacitive sensor (Sec.~\ref{sec:tagdesign}).
Each input works over a limited resistance range, within which its property stays in its valid range, e.g., ${0<W<0.5}$.
Off-the-shelf sensors, however, span very different resistance ranges: an NTC thermistor may be specified anywhere from 10\,k$\Omega$ to 1\,M$\Omega$, and a photoresistor varies from a few kilohms in bright light to megohms in the dark.
To solve this problem, we fit a resistive or capacitive sensor to an input in one of three ways: scaling the capacitor, adding series and parallel resistors, or, for $\varphi$, choosing the divider.
A voltage-output sensor instead sets a threshold or the bias voltage directly.

\noindent\textbf{Scaling the Capacitor.}
The four timing properties depend on their sensors through RC products (Eqs.~\eqref{eq:tag_duty_cycle}, \eqref{eq:tag_work_sleep}, and~\eqref{eq:tag_delay}), so a larger capacitor shifts the resistance range of an input toward lower resistances, and a smaller one toward higher resistances.
Since $W$ and $\delta$ also scale with $f_0$, $C_W$ and $C_\delta$ are chosen for the fundamental frequency of each tag, whereas the work and sleep durations do not depend on $f_0$.
A capacitive sensor can instead replace $C_W$ or $C_\delta$, with the resistor fixed to set the range; $C_T$ is shared by two inputs and is not replaced.

\noindent\textbf{Series and Parallel Resistors.}
When the sensor's range is wider than that of its input, we connect it through a series resistor $R_s$ and a parallel resistor $R_p$:
\begin{equation}
    R_{\mathrm{eq}}=R_s+\frac{\bm{R}\,R_p}{\bm{R}+R_p}.
    \label{eq:app_network}
\end{equation}
As the sensor resistance $R$ varies from zero to an open circuit, $R_{\mathrm{eq}}$ stays between $R_s$ and $R_s+R_p$, so $R_s$ keeps $W$ below 0.5 and $R_p$ keeps it above zero.
For example, the GL5549A photoresistor drops from several hundred kilohms at 1\,lx to about 10\,k$\Omega$ at 250\,lx; with $R_s=27$\,k$\Omega$ and $R_p=360$\,k$\Omega$, its pulse width $W$ spans 0.11 to 0.47 over this range.

\noindent\textbf{Relative Phase Input.}
The $\varphi$ input reads a bias voltage rather than a time.
A resistive sensor forms a voltage divider with fixed resistors, as either the upper or the lower resistor, and the fixed resistors place its range within the bias range that the varactor uses.

\noindent\textbf{Voltage-Output Sensors.}
The same circuits also accept sensors that output a voltage, such as analog temperature ICs and amplified photodiodes.
Each of the four timing properties is set by the time a capacitor takes to charge to a threshold voltage, so using the sensor voltage as this threshold sets the property directly.
The $\varphi$ input accepts a voltage-output sensor that sets the bias.

%% file: Main.bbl
\begin{thebibliography}{10}

\bibitem{arthaber2015spread}
H.~Arthaber, T.~Faseth, and F.~Galler.
\newblock Spread-spectrum based ranging of passive {UHF {EPC} RFID} tags.
\newblock {\em IEEE Communications Letters}, 2015.

\bibitem{hawkeye}
K.~M. Bae, H.~Moon, S.-M. Sohn, and S.~M. Kim.
\newblock {Hawkeye}: Hectometer-range subcentimeter localization for large-scale {mmWave} backscatter.
\newblock In {\em MobiSys}, 2023.

\bibitem{bhat2024zensetag}
N.~Bhat, A.~Gupta, I.~Bansal, H.~Govindarajan, and D.~Bharadia.
\newblock {ZenseTag}: An {RFID} assisted twin-tag single antenna {COTS} sensor interface.
\newblock In {\em SenSys}, 2024.

\bibitem{cardamis2025leafeon}
M.~Cardamis, H.~Jia, H.~Qian, W.~Chen, Y.~Yan, O.~Ghannoum, A.~Quigley, C.~T. Chou, and W.~Hu.
\newblock {Leafeon}: Toward accurate sensing of leaf water content for protected cropping with {mmWave} radar.
\newblock {\em IEEE Internet of Things Journal}, 2025.

\bibitem{chae2024mmcomb}
Y.~Chae, Z.~Lin, K.~Bae, S.~M. Kim, and P.~Pathak.
\newblock {mmComb}: High-speed {mmWave} commodity {WiFi} backscatter.
\newblock In {\em NSDI}, 2024.

\bibitem{bletsas}
S.-N. Daskalakis, S.~D. Assimonis, E.~Kampianakis, and A.~Bletsas.
\newblock Soil moisture scatter radio networking with low power.
\newblock {\em IEEE Transactions on Microwave Theory and Techniques}, 2016.

\bibitem{ding2026serena}
R.~Ding, H.~Jin, R.~Wang, Z.~Chen, G.~Fan, F.~Shen, L.~Su, X.~Tian, L.~Kong, and G.~Chen.
\newblock Spatially selective radar backscatter communication.
\newblock In {\em MobiCom}, 2026.

\bibitem{rftactrix}
Y.~Dong, Y.~Liang, X.~Li, X.~Chen, and J.~Wang.
\newblock {RF-Tactrix}: Fingerprint-inspired battery-free, wireless force sensing and localization on {2D} surfaces.
\newblock In {\em MobiCom}, 2026.

\bibitem{dsouza2026cheetah}
V.~Dsouza, P.~Pawełczak, A.~Montanari, and A.~S. Thangarajan.
\newblock {Cheetah}: A new paradigm for battery-free wearable devices.
\newblock In {\em SenSys}, 2026.

\bibitem{du2023tiscatter}
C.~Du, J.~Liu, S.~Wang, R.~Zhang, W.~Gong, and J.~Yu.
\newblock Timespan-based backscatter using a single {COTS} receiver.
\newblock In {\em MobiSys}, 2023.

\bibitem{livetag}
C.~Gao, Y.~Li, and X.~Zhang.
\newblock {LiveTag}: Sensing human-object interaction through passive chipless {WiFi} tags.
\newblock In {\em NSDI}, 2018.

\bibitem{ecocapsule}
Z.~Gong, L.~Han, Z.~An, L.~Yang, S.~Ding, and Y.~Xiang.
\newblock Empowering smart buildings with self-sensing concrete for structural health monitoring.
\newblock In {\em SIGCOMM}, 2022.

\bibitem{guo2022transformer}
X.~Guo, Y.~He, Z.~Yu, J.~Zhang, Y.~Liu, and L.~Shangguan.
\newblock {RF-transformer}: A unified backscatter radio hardware abstraction.
\newblock In {\em MobiCom}, 2022.

\bibitem{wiforce}
A.~Gupta, C.~Girerd, M.~Dunna, Q.~Zhang, R.~Subbaraman, T.~K. Morimoto, and D.~Bharadia.
\newblock {WiForce}: Wireless sensing and localization of contact forces on a space continuum.
\newblock In {\em NSDI}, 2021.

\bibitem{rfeats}
U.~Ha, J.~Leng, A.~Khaddaj, and F.~Adib.
\newblock Food and liquid sensing in practical environments using {RFIDs}.
\newblock In {\em NSDI}, 2020.

\bibitem{netscatter}
M.~Hessar, A.~Najafi, and S.~Gollakota.
\newblock {NetScatter}: Enabling large-scale backscatter networks.
\newblock In {\em NSDI}, 2019.

\bibitem{lfbackscatter}
P.~Hu, P.~Zhang, and D.~Ganesan.
\newblock {Laissez-Faire}: Fully asymmetric backscatter communication.
\newblock In {\em SIGCOMM}, 2015.

\bibitem{ibrahim2024scaled}
M.~Ibrahim, A.~Bansal, K.~Yuan, J.~Zhang, and S.~Kumar.
\newblock Towards ubiquitous {IoT} through long range wireless energy harvesting.
\newblock In {\em MobiHoc}, 2024.

\bibitem{ji2023wifi3d}
S.~Ji, X.~Zhang, Y.~Zheng, and M.~Li.
\newblock Construct {3D} hand skeleton with commercial {WiFi}.
\newblock In {\em SenSys}, 2023.

\bibitem{jiang2018canon}
C.~Jiang, Y.~He, M.~Jin, X.~Zheng, and J.~Guo.
\newblock {Canon}: Exploiting channel diversity for reliable parallel decoding in backscatter communication.
\newblock In {\em ICNP}, 2018.

\bibitem{jiang2018orientation}
C.~Jiang, Y.~He, X.~Zheng, and Y.~Liu.
\newblock Orientation-aware {RFID} tracking with centimeter-level accuracy.
\newblock In {\em IPSN}, 2018.

\bibitem{willow}
J.~Jiang, J.~Wang, Y.~Chen, S.~Tong, P.~Xie, Y.~Liu, and Y.~Liu.
\newblock {Willow}: Practical {WiFi} backscatter localization with parallel tags.
\newblock In {\em MobiSys}, 2024.

\bibitem{jiao2024zeroecg}
W.~Jiao, J.~Wang, X.~Gao, L.~Du, Y.~Li, L.~Zhao, D.~Fang, and X.~Chen.
\newblock {ZEROECG}: Zero-sensation {ECG} monitoring by exploring {RFID MOSFET}.
\newblock In {\em MobiCom}, 2024.

\bibitem{jin2018rfwear}
H.~Jin, J.~Wang, Z.~Yang, S.~Kumar, and J.~Hong.
\newblock {RF-Wear}: Towards wearable everyday skeleton tracking using passive {RFIDs}.
\newblock In {\em UbiComp}, 2018.

\bibitem{jin2018wish}
H.~Jin, J.~Wang, Z.~Yang, S.~Kumar, and J.~Hong.
\newblock {WiSh}: Towards a wireless shape-aware world using passive {RFIDs}.
\newblock In {\em MobiSys}, 2018.

\bibitem{hubble}
M.~Jin, Y.~He, X.~Meng, D.~Fang, and X.~Chen.
\newblock Parallel backscatter in the wild: When burstiness and randomness play with you.
\newblock In {\em MobiCom}, 2018.

\bibitem{fliptracer}
M.~Jin, Y.~He, X.~Meng, Y.~Zheng, D.~Fang, and X.~Chen.
\newblock {FlipTracer}: Practical parallel decoding for backscatter communication.
\newblock In {\em MobiCom}, 2017.

\bibitem{jung2019dutycycle}
J.~Jung, K.~Pham, J.~Kang, J.~Song, S.-J. Lee, and Y.~Yi.
\newblock Hierarchical duty-cycling of wireless sensors.
\newblock In {\em ICCCN}, 2019.

\bibitem{katanbaf2021multiscatter}
M.~Katanbaf, A.~Saffari, and J.~R. Smith.
\newblock {MultiScatter}: Multistatic backscatter networking for battery-free sensors.
\newblock In {\em SenSys}, 2021.

\bibitem{khanna2024handblind}
P.~Khanna, I.~V. Ramakrishnan, S.~Jain, X.~Bi, and A.~Balasubramanian.
\newblock Hand gesture recognition for blind users by tracking {3D} gesture trajectory.
\newblock In {\em CHI}, 2024.

\bibitem{kim2022pvot}
J.~Kim, E.~Kim, S.~Jeon, J.~Ahn, H.~Jun, and H.~Cha.
\newblock {PVoT}: Reconfigurable photovoltaic array for indoor light energy-powered batteryless devices.
\newblock {\em IEEE Transactions on Computer-Aided Design of Integrated Circuits and Systems}, 2022.

\bibitem{kortbeek2020bfree}
V.~Kortbeek, A.~Bakar, S.~Cruz, K.~S. Yildirim, P.~Pawełczak, and J.~Hester.
\newblock {BFree}: Enabling battery-free sensor prototyping with {Python}.
\newblock {\em Proceedings of the ACM on Interactive, Mobile, Wearable and Ubiquitous Technologies}, 2020.

\bibitem{li2024cyclops}
L.~Li, B.~Shang, Y.~Wu, J.~Xiong, X.~Chen, and Y.~Xie.
\newblock {Cyclops}: A nanomaterial-based, battery-free intraocular pressure ({IOP}) monitoring system inside contact lens.
\newblock In {\em NSDI}, 2024.

\bibitem{li2025impedance}
L.~Li, Y.~Wu, M.~Kim, B.~Shang, J.~Xiong, W.~Xu, X.~Chen, and Y.~Xie.
\newblock From signal-based to impedance-based sensing: A paradigm shift for plug-and-play, mobile, and sensitive battery-free sensing.
\newblock In {\em MobiCom}, 2025.

\bibitem{li2026matrix}
Y.~Li, W.~Ling, T.~Lu, B.~Dao, Y.-C. Chen, V.~Ranganathan, L.~Qiu, and J.~Wang.
\newblock A single-chain analog backscatter tag for multi-sensor multiplexing.
\newblock In {\em SenSys}, 2026.

\bibitem{liang2023rfchord}
B.~Liang, P.~Wang, R.~Zhao, H.~Guo, P.~Zhang, J.~Guo, S.~Zhu, H.~H. Liu, X.~Zhang, and C.~Xu.
\newblock {RF-Chord}: Towards deployable {RFID} localization system for logistic networks.
\newblock In {\em NSDI}, 2023.

\bibitem{ltc6906}
{Linear Technology}.
\newblock {LTC6906}: Micropower, {10~kHz} to {1~MHz} resistor set oscillator in {SOT-23}.
\newblock Datasheet, 2005.
\newblock \url{https://www.analog.com/en/products/ltc6906.html}.

\bibitem{liu2019fabric}
R.~Liu, Q.~Shao, S.~Wang, C.~Ru, D.~Balkcom, and X.~Zhou.
\newblock Reconstructing human joint motion with computational fabrics.
\newblock {\em Proceedings of the ACM on Interactive, Mobile, Wearable and Ubiquitous Technologies}, 2019.

\bibitem{liu2021wrhand}
Y.~Liu, C.~Lin, and Z.~Li.
\newblock {WR-Hand}: Wearable armband can track user's hand.
\newblock {\em Proceedings of the ACM on Interactive, Mobile, Wearable and Ubiquitous Technologies}, 2021.

\bibitem{ma2019solargest}
D.~Ma, G.~Lan, M.~Hassan, W.~Hu, M.~B. Upama, A.~Uddin, and M.~Youssef.
\newblock {SolarGest}: Ubiquitous and battery-free gesture recognition using solar cells.
\newblock In {\em MobiCom}, 2019.

\bibitem{mohammed2025bodyring}
N.~Mohammed, R.~W. Jackson, S.~I. Lee, and J.~Gummeson.
\newblock Intra-body backscattering for wearable ring sensor.
\newblock In {\em BSN}, 2025.

\bibitem{handysense}
S.~Mu, J.~Wang, X.~Chai, X.~Li, T.~Wu, and W.~Ding.
\newblock {HandySense}: A multimodal collection system for human two-handed dexterous manipulation.
\newblock In {\em International Workshop on Physics Embedded AI Solutions in Mobile Computing}, 2024.

\bibitem{murphy2026wire}
D.~Murphy, J.~Zhu, A.~Gadre, A.~Torralba, P.~P. Liang, W.~Matusik, and Y.~Luo.
\newblock {WiReSens} toolkit: An open-source platform towards accessible wireless tactile sensing.
\newblock In {\em TEI}, 2026.

\bibitem{na2023leggiero}
X.~Na, X.~Guo, Z.~Yu, J.~Zhang, Y.~He, and Y.~Liu.
\newblock {Leggiero}: Analog {WiFi} backscatter with payload transparency.
\newblock In {\em MobiSys}, 2023.

\bibitem{quinid}
X.~Na, J.~Zhang, J.~Zhang, X.~Guo, Y.~Zou, M.~Jin, Y.~Sun, Y.~Liu, and Y.~He.
\newblock {QuinID}: Enabling {FDMA}-based fully parallel {RFID} with frequency-selective antenna.
\newblock In {\em MobiCom}, 2025.

\bibitem{hdvideo}
S.~Naderiparizi, M.~Hessar, V.~Talla, S.~Gollakota, and J.~R. Smith.
\newblock Towards battery-free {HD} video streaming.
\newblock In {\em NSDI}, 2018.

\bibitem{ni2024rehsense}
T.~Ni, Z.~Sun, M.~Han, Y.~Xie, G.~Lan, Z.~Li, T.~Gu, and W.~Xu.
\newblock {REHSense}: Towards battery-free wireless sensing via radio frequency energy harvesting.
\newblock In {\em MobiHoc}, 2024.

\bibitem{nolan2023keystub}
J.~Nolan, K.~Qian, and X.~Zhang.
\newblock {KeyStub}: A passive {RFID}-based keypad interface using resonant stubs.
\newblock {\em Proceedings of the ACM on Interactive, Mobile, Wearable and Ubiquitous Technologies}, 2023.

\bibitem{bigroup}
J.~Ou, M.~Li, and Y.~Zheng.
\newblock Come and be served: Parallel decoding for {COTS RFID} tags.
\newblock In {\em MobiCom}, 2015.

\bibitem{pan2025cgmm}
H.~Pan, Y.~Wang, J.~Liu, R.~Ma, L.~Qiu, Y.-C. Chen, G.~Xue, and J.~Ren.
\newblock {CGMM}: Non-invasive continuous glucose monitoring in wearables using metasurfaces.
\newblock In {\em MobiCom}, 2025.

\bibitem{park2021sign}
H.~Park, Y.~Lee, and J.~Ko.
\newblock Enabling real-time sign language translation on mobile platforms with on-board depth cameras.
\newblock {\em Proceedings of the ACM on Interactive, Mobile, Wearable and Ubiquitous Technologies}, 2021.

\bibitem{park2011egesture}
T.~Park, J.~Lee, I.~Hwang, C.~Yoo, L.~Nachman, and J.~Song.
\newblock {E-Gesture}: A collaborative architecture for energy-efficient gesture recognition with hand-worn sensor and mobile devices.
\newblock In {\em SenSys}, 2011.

\bibitem{rtsense}
S.~Pradhan and L.~Qiu.
\newblock {RTSense}: Passive {RFID} based temperature sensing.
\newblock In {\em SenSys}, 2020.

\bibitem{ranganathan2018rfbandaid}
V.~Ranganathan, S.~Gupta, J.~Lester, J.~R. Smith, and D.~Tan.
\newblock {RF Bandaid}: A fully-analog and passive wireless interface for wearable sensors.
\newblock {\em Proceedings of the ACM on Interactive, Mobile, Wearable and Ubiquitous Technologies}, 2018.

\bibitem{ren2023prism}
Y.~Ren, P.~Cai, J.~Jiang, J.~Du, and Z.~Cao.
\newblock {Prism}: High-throughput {LoRa} backscatter with non-linear chirps.
\newblock In {\em INFOCOM}, 2023.

\bibitem{rohal2024crosstalk}
S.~Rohal, D.~Y. Lee, C.~Ruiz, J.~Zhang, J.~Fagert, J.~Han, and S.~Pan.
\newblock Don't crosstalk to me: Origami structure-augmented sensing for scalable surface pressure monitoring.
\newblock In {\em SenSys}, 2024.

\bibitem{sample2008wisp}
A.~P. Sample, D.~J. Yeager, P.~S. Powledge, A.~V. Mamishev, and J.~R. Smith.
\newblock Design of an {RFID}-based battery-free programmable sensing platform.
\newblock {\em IEEE Transactions on Instrumentation and Measurement}, 2008.

\bibitem{sun2024gastag}
X.~Sun, J.~Xiong, C.~Feng, X.~Li, J.~Zhang, B.~Li, D.~Fang, and X.~Chen.
\newblock {Gastag}: A gas sensing paradigm using graphene-based tags.
\newblock In {\em MobiCom}, 2024.

\bibitem{sun2024rfegg}
Z.~Sun, T.~Ni, Y.~Chen, D.~Duan, K.~Liu, and W.~Xu.
\newblock {RF-Egg}: An {RF} solution for fine-grained multi-target and multi-task egg incubation sensing.
\newblock In {\em MobiCom}, 2024.

\bibitem{batteryfreephone}
V.~Talla, B.~Kellogg, S.~Gollakota, and J.~R. Smith.
\newblock Battery-free cellphone.
\newblock {\em Proceedings of the ACM on Interactive, Mobile, Wearable and Ubiquitous Technologies}, 2017.

\bibitem{truong2018capband}
H.~Truong, S.~Zhang, U.~Muncuk, P.~Nguyen, N.~Bui, A.~Nguyen, Q.~Lv, K.~Chowdhury, T.~Dinh, and T.~Vu.
\newblock {CapBand}: Battery-free successive capacitance sensing wristband for hand gesture recognition.
\newblock In {\em SenSys}, 2018.

\bibitem{tse2005fundamentals}
D.~Tse and P.~Viswanath.
\newblock {\em Fundamentals of Wireless Communication}.
\newblock Cambridge University Press, 2005.

\bibitem{varshney2017lorea}
A.~Varshney, O.~Harms, C.~P{\'e}rez-Penichet, C.~Rohner, F.~Hermans, and T.~Voigt.
\newblock {LoRea}: A backscatter architecture that achieves a long communication range.
\newblock In {\em SenSys}, 2017.

\bibitem{varshney2017vls}
A.~Varshney, A.~Soleiman, L.~Mottola, and T.~Voigt.
\newblock Battery-free visible light sensing.
\newblock In {\em VLCS}, 2017.

\bibitem{varshney2019tunnel}
A.~Varshney, A.~Soleiman, and T.~Voigt.
\newblock {TunnelScatter}: Low power communication for sensor tags using tunnel diodes.
\newblock In {\em MobiCom}, 2019.

\bibitem{vu2023etag}
H.~Vu, H.~Chung, C.~Y. Choi, and Y.~Kim.
\newblock {eTag}: An energy-neutral ear tag for real-time body temperature monitoring of dairy cattle.
\newblock In {\em MobiCom}, 2023.

\bibitem{wang2018multitouch}
C.~Wang, J.~Liu, Y.~Chen, H.~Liu, L.~Xie, W.~Wang, B.~He, and S.~Lu.
\newblock Multi-touch in the air: Device-free finger tracking and gesture recognition via {COTS} {RFID}.
\newblock In {\em INFOCOM}, 2018.

\bibitem{wang2018rfecg}
C.~Wang, L.~Xie, W.~Wang, Y.~Chen, Y.~Bu, and S.~Lu.
\newblock {RF-ECG}: Heart rate variability assessment based on {COTS} {RFID} tag array.
\newblock {\em Proceedings of the ACM on Interactive, Mobile, Wearable and Ubiquitous Technologies}, 2018.

\bibitem{wang2020soil}
J.~Wang, L.~Chang, S.~Aggarwal, O.~Abari, and S.~Keshav.
\newblock Soil moisture sensing with commodity {RFID} systems.
\newblock In {\em MobiSys}, 2020.

\bibitem{buzz}
J.~Wang, H.~Hassanieh, D.~Katabi, and P.~Indyk.
\newblock Efficient and reliable low-power backscatter networks.
\newblock In {\em SIGCOMM}, 2012.

\bibitem{fastloc}
J.~Wang, V.~Ranganathan, J.~Lester, and S.~Kumar.
\newblock Ultra low-latency backscatter for fast-moving location tracking.
\newblock {\em Proceedings of the ACM on Interactive, Mobile, Wearable and Ubiquitous Technologies}, 2022.

\bibitem{wang2026metatap}
J.~Wang, B.~Xie, M.~Cui, Y.~Liu, X.~Zhang, R.~Liu, H.~Zeng, Z.~Cao, J.~Xiong, and T.~Li.
\newblock {MetaTap}: Resonance-splitting-based multi-dip encoding for high-resolution water contaminant sensing.
\newblock {\em Proceedings of the ACM on Interactive, Mobile, Wearable and Ubiquitous Technologies}, 2026.

\bibitem{wang2026soilnutri}
J.~Wang, B.~Xie, Y.~Liu, M.~Cui, X.~Zhang, G.~Wang, K.~Sun, Z.~Cao, H.~Zeng, Q.~Jin, Y.~Dong, H.~Li, J.~Xiong, and T.~Li.
\newblock {SoilNutri}: A passive metasurface-based, low-cost system for soil moisture and nitrogen monitoring.
\newblock {\em Proceedings of the ACM on Interactive, Mobile, Wearable and Ubiquitous Technologies}, 2026.

\bibitem{tagmic}
Q.~Wang, C.~Qian, P.~Yan, S.~Zhang, and H.~Zeng.
\newblock A batteryless wireless microphone using {RF} backscatter.
\newblock {\em Proceedings of the ACM on Interactive, Mobile, Wearable and Ubiquitous Technologies}, 2025.

\bibitem{wang2024poseacoustic}
S.~Wang, X.~Wang, W.~Jiang, C.~Miao, Q.~Cao, H.~Wang, K.~Sun, H.~Xue, and L.~Su.
\newblock Towards smartphone-based {3D} hand pose reconstruction using acoustic signals.
\newblock {\em ACM Transactions on Sensor Networks}, 2024.

\bibitem{wang2026isacsoil}
Y.~Wang, Y.~Liu, J.~Lin, Y.~Ren, Y.~Dong, and T.~Li.
\newblock {ISACSoil}: Multi-layer soil moisture sensing with {LoRa} cross-soil communication.
\newblock In {\em WiOpt}, 2026.

\bibitem{wang2020tagbreathe}
Y.~Wang and Y.~Zheng.
\newblock {TagBreathe}: Monitor breathing with commodity {RFID} systems.
\newblock {\em IEEE Transactions on Mobile Computing}, 2020.

\bibitem{wu2021echowrite}
K.~Wu, Q.~Yang, B.~Yuan, Y.~Zou, R.~Ruby, and M.~Li.
\newblock {EchoWrite}: An acoustic-based finger input system without training.
\newblock {\em IEEE Transactions on Mobile Computing}, 2021.

\bibitem{xie2024enabling}
M.~Xie, M.~Jin, F.~Zhu, Y.~Zhang, X.~Tian, X.~Wang, and C.~Zhou.
\newblock Enabling high-rate backscatter sensing at scale.
\newblock In {\em MobiCom}, 2024.

\bibitem{xu2018tutorial}
C.~Xu, L.~Yang, and P.~Zhang.
\newblock Practical backscatter communication systems for battery-free {Internet of Things}: A tutorial and survey of recent research.
\newblock {\em IEEE Signal Processing Magazine}, 2018.

\bibitem{xu2022retromumimo}
K.~Xu, C.~Gong, B.~Liang, Y.~Wu, B.~Di, L.~Song, and C.~Xu.
\newblock Low-latency visible light backscatter networking with {RetroMUMIMO}.
\newblock In {\em SenSys}, 2022.

\bibitem{yeager2008wisp}
D.~J. Yeager, A.~P. Sample, and J.~R. Smith.
\newblock {WISP}: A passively powered {UHF RFID} tag with sensing and computation.
\newblock In S.~A. Ahson and M.~Ilyas, editors, {\em RFID Handbook: Applications, Technology, Security, and Privacy}. CRC Press, 2008.

\bibitem{yildiz2026bionic}
E.~Yildiz, D.~Cavedon, S.~A. Putelli, J.~Hester, and K.~S. Yildirim.
\newblock {BIONIC}: A co-designed hardware and runtime for time-sensitive battery-free {IoT}.
\newblock In {\em MobiSys}, 2026.

\bibitem{zhang2011moo}
H.~Zhang, J.~Gummeson, B.~Ransford, and K.~Fu.
\newblock {Moo}: A batteryless computational {RFID} and sensing platform.
\newblock Technical Report UM-CS-2011-020, University of Massachusetts Amherst, 2011.

\bibitem{zhang2023ochid}
S.~Zhang, T.~Zheng, Z.~Chen, J.~Hu, A.~Khamis, J.~Liu, and J.~Luo.
\newblock {OCHID-Fi}: Occlusion-robust hand pose estimation in {3D} via {RF}-vision.
\newblock In {\em ICCV}, 2023.

\bibitem{zhang2018findroid}
Y.~Zhang, T.~Gu, C.~Luo, V.~Kostakos, and A.~Seneviratne.
\newblock {FinDroidHR}: Smartwatch gesture input with optical heartrate monitor.
\newblock {\em Proceedings of the ACM on Interactive, Mobile, Wearable and Ubiquitous Technologies}, 2018.

\bibitem{micarray}
J.~Zhao, W.~Gong, and J.~Liu.
\newblock Microphone array backscatter: An application-driven design for lightweight spatial sound recording over the air.
\newblock In {\em MobiCom}, 2021.

\bibitem{ofdmabackscatter}
R.~Zhao, F.~Zhu, Y.~Feng, S.~Peng, X.~Tian, H.~Yu, and X.~Wang.
\newblock {OFDMA}-enabled {Wi-Fi} backscatter.
\newblock In {\em MobiCom}, 2019.

\bibitem{zheng2018red}
Y.~Zheng, Y.~He, M.~Jin, X.~Zheng, and Y.~Liu.
\newblock {RED}: {RFID}-based eccentricity detection for high-speed rotating machinery.
\newblock In {\em INFOCOM}, 2018.

\bibitem{zheng2019widar3}
Y.~Zheng, Y.~Zhang, K.~Qian, G.~Zhang, Y.~Liu, C.~Wu, and Z.~Yang.
\newblock Zero-effort cross-domain gesture recognition with {Wi-Fi}.
\newblock In {\em MobiSys}, 2019.

\bibitem{digiscatter}
F.~Zhu, Y.~Feng, Q.~Li, X.~Tian, and X.~Wang.
\newblock {DigiScatter}: Efficiently prototyping large-scale {OFDMA} backscatter networks.
\newblock In {\em MobiSys}, 2020.

\bibitem{zhu2025nano}
F.~Zhu, J.~Shen, W.~Li, J.~Luo, R.~Zhao, L.~Zhong, B.~Wang, and X.~Tian.
\newblock {NanoScatter}: Towards ambient {IoT}.
\newblock In {\em MobiCom}, 2025.

\bibitem{satori}
Y.~Zou, X.~Na, Y.~Sun, Y.~Chen, and Y.~He.
\newblock {Satori}: In-band analog backscatter for audio transmission.
\newblock In {\em MobiSys}, 2025.

\end{thebibliography}
